\documentclass[journal]{IEEEtran}

\usepackage{amssymb,amsthm,amsmath}
\usepackage{graphicx}                       
\usepackage{epstopdf}
\usepackage{siunitx}                        
\usepackage{subfigure}                      
\usepackage{fancyhdr}                       
\usepackage{balance}                        
\usepackage[hidelinks]{hyperref}            

\graphicspath{{../}{./figures/}}
\UseRawInputEncoding

\newtheorem{proposition}{Proposition}
\newtheorem{problem}{Problem}
\newtheorem{remark}{Remark}
\newtheorem{lemma}{Lemma}
\newtheorem{theorem}{Theorem}

\newtheorem{definition}{Definition}

\newtheorem{example}{Example}
\usepackage{booktabs}
\usepackage{threeparttable}
\usepackage{multirow}
\usepackage{url}
\usepackage{algorithm}
\usepackage[noend]{algpseudocode}

\usepackage{enumitem}
\usepackage{tabularray}
\usepackage{tabu}
\usepackage{booktabs}
\usepackage{stfloats}
\usepackage{cite}
\usepackage{mathrsfs}

\usepackage{xcolor,soul,framed} 
\colorlet{shadecolor}{yellow}
\hypersetup{
colorlinks=true,
linkcolor=blue,
anchorcolor=red,
citecolor=blue
}

\begin{document}
\title{\LARGE \bf
Quantifying Data Informativity for Behavioral System Characterization
}
%
%

\author{Dongjun Li$^{1}$, Kaixiang Zhang$^{2}$, Zhaojian Li$^{2}$, and Ziyou Song$^{1*}$
\thanks{(Corresponding author: Ziyou Song.)}
\thanks{$^{1}$D. Li, and Z. Song is with the Department of Electrical Engineering and Computer Science, University of Michigan, Ann Arbor, 48109, MI, USA (email: {\tt\small dongjli@umich.edu; ziyou@umich.edu})}
\thanks{$^{2}$K. Zhang and Z. Li are with the Department of Mechanical Engineering, Michigan State University, East Lansing, MI 48824 USA (email:
        {\tt\small zhangk64@msu.edu; lizhaoj1@msu.edu}) }%
}
\maketitle 

\begin{abstract}
Data informativity has been extensively studied for system identification, property verification, and data-driven control, but a computable criterion is still lacking for directly and quantitatively assessing the capability of a finite input-output trajectory in characterizing the underlying system dynamics. This paper addresses this problem in the context of direct data-driven predictive control of unknown linear time-invariant systems, where reliable prediction and control hinge on the representational capability of the collected data. Instead of evaluating data quality through parametric model-estimation errors, prescribed excitation orders, or explicit system-specific priors, we assess the capability directly in the trajectory space induced by the collected data. We decompose behavioral data informativity into two complementary components. Internal informativity concerns whether the data-induced representation assigns a unique response to every admissible prescribed trajectory condition and is characterized through a nullspace-inclusion relation. External informativity concerns whether the collected trajectories sufficiently and robustly cover the relevant behavioral subspace. These results lead to computable and non-binary internal and external Data Informativity Indices (DII), together with perturbation analyses that characterize the effects of noise and weak excitation on system representation. By combining the two indices, the proposed criterion enables a fully data-dependent and quantitative assessment of behavioral data informativity. It also provides diagnostic insights to distinguish genuinely informative datasets from those affected by weak excitation or noise-induced ambiguity.
\end{abstract}



%
\IEEEpeerreviewmaketitle

\section{Introduction}
\label{sec:introduction}
Modern engineering systems increasingly rely on data for modeling, prediction, optimization, and control. In learning-based and data-driven methodologies, the performance of a downstream task is determined not only by the algorithm being used, but also by the intrinsic information contained in the collected data \cite{hjalmarsson2005experiment,chaloner1995bayesian}. For dynamical systems, this issue is particularly critical because finite input-output trajectories must encode temporal dependencies, latent state information, and sufficient excitation before they can be reliably used for system characterization or controller synthesis. Hence, a fundamental question is not merely how to use data, but whether the available data are informative enough for the intended system-theoretic task.

Data-driven control has emerged as a powerful paradigm for analyzing and controlling unknown dynamical systems directly from measured trajectories, without necessarily constructing an explicit parametric model \cite{markovsky2008data,de2019formulas,markovsky2021behavioral}. Traditional control design typically proceeds by deriving a first-principles model or identifying a state-space realization from data. However, obtaining a reliable parametric model may be costly, sensitive to structural mismatch, and conceptually indirect when the objective is to use input-output data for prediction and control \cite{dorfler2022bridging}. In contrast, behavioral and direct data-driven methods, represented by Willems' Fundamental Lemma~\cite{willems2005note} and Data-Enabled Predictive Control (DeePC)~\cite{coulson2019data,berberich2020data,verheijen2023handbook,berberich2025overview}, show that measured trajectories themselves can serve as a representation of system behavior and can be used directly for predictive control synthesis.

A central concept underlying these methods is \emph{data informativity}~\cite{van2020data,van2023informativity}. Broadly speaking, data informativity concerns whether a finite dataset contains sufficient information to certify or achieve a desired system-theoretic objective, such as identifying a model, verifying a property, designing a controller, or representing system behavior \cite{van2020data,van2022data,van2023quadratic,van2023informativity}. For the purpose of this paper, two related lines of work are particularly relevant.
The first direction studies \emph{property-oriented data informativity} for control and system analysis \cite{trentelman2021informativity,van2022tutorial,van2020data,van2023informativity,van2023quadratic}. These studies characterize whether all systems consistent with the measured data satisfy a prescribed property, such as controllability, stabilizability, or the existence of a stabilizing controller \cite{van2020noisy,van2022data,van2023quadratic}. It provides a principled alternative to the classical ``identify-then-control'' paradigm, since certain control objectives can be certified directly from data without uniquely identifying the underlying system. However, these results are typically tied to a specific property or controller class and often yield binary feasibility-type certificates, rather than a quantitative assessment of how informative the data are for trajectory-space characterization.

The second direction concerns data quality in system identification and direct data-driven prediction. In classical experiment design, tools such as the Fisher information matrix (FIM) quantify the sensitivity of parametric estimators and provide well-established optimality criteria for system identification \cite{hjalmarsson2005experiment,chaloner1995bayesian}. However, FIM presupposes a known parametric model structure, and is therefore not intrinsic to a nonparametric behavioral representation based solely on input-output trajectories. In behavioral data-driven control, persistency of excitation (PE) and rank conditions play a fundamental role by ensuring exact trajectory representation for noise-free LTI systems \cite{willems2005note,van2020willems,berberich2020trajectory,markovsky2021behavioral}. However, such conditions are essentially binary and can be numerically fragile: measurement noise may lift zero singular values and make a rank-deficient matrix appear full rank, whereas weak excitation may satisfy a rank condition while yielding severe numerical ill-conditioning. Recent quantitative PE-type results, such as the $\alpha$-PE condition~\cite{coulson2022quantitative} and effective singular-value-ratio-based criteria~\cite{zhou2025effective}, further relate excitation richness and robustness to the singular values of data matrices. These results provide important guidance for input design and robustness analysis, but they primarily quantify excitation strength, rather than the intrinsic capability of the resulting data-induced representation to characterize system behavior.

Despite these advances, existing tools do not yet provide a direct criterion for quantifying the inherent capability of a finite dataset to characterize the underlying system dynamics. 
This capability is crucial not only for representing an unknown system from collected trajectories, but also for assessing the reliability of predictive controllers built upon such representations. Classical conditions, including PE, full row rank analysis, and Willems' Fundamental Lemma~\cite{willems2005note}, provide the foundation for exact behavioral representation. However, their direct use as practical informativity criteria for finite and noisy datasets faces several limitations.
\begin{itemize}
    \item \emph{Data-dependent characterization.} Within the LTI behavioral setting, existing exact-representation conditions are typically expressed through prescribed structural or excitation requirements, such as sufficiently rich inputs, sufficiently long initialization horizons, or prior knowledge related to the system order or lag \cite{coulson2019data}. As a result, it remains nontrivial to assess directly from the collected input-output trajectories whether the data contain sufficient information for behavioral characterization.

    \item \emph{Non-binary quantification under perturbations.} Measurement noise perturbs the trajectories and destroys the exact algebraic relations required by noise-free behavioral representation. Binary rank or feasibility conditions cannot quantify the degree to which trajectory-characterization capability is degraded by such perturbations.

    \item \emph{Distinguishing weak excitation from noise-induced effects.} Rank-based and PE-based conditions are fragile in noisy or weakly excited regimes. Noise may lift zero singular values and make a rank-deficient data matrix appear full rank \cite{coulson2022quantitative}, whereas weak excitation may satisfy a nominal rank condition but still lead to severe numerical ill-conditioning. A quantitative criterion is therefore needed to separate genuine behavioral coverage from noise-induced spectral inflation and weak-excitation effects.
\end{itemize}

To address these challenges, this paper develops a data-dependent criterion for the informativity of unknown LTI systems. The criterion is purely data-dependent in the sense that it is computed directly from input-output trajectory matrices and does not require an identified state-space realization, system matrices, or controllability and observability priors. Rather than measuring data quality through model-estimation errors or binary excitation tests, the proposed framework evaluates how reliably the data-induced representation can characterize admissible system behavior.

The key idea is to decompose data informativity into two complementary components. 
Particularly, \emph{internal informativity} concerns uniqueness and consistency of the data-induced representation, and \emph{external informativity} concerns behavioral coverage and numerical robustness.
Only when both aspects are satisfied can a finite input-output dataset be regarded as informative for reliable trajectory-based system characterization.
The main contributions are summarized as follows.

\begin{enumerate} 
    \item We formulate data informativity as the capability of finite input-output data to characterize the system dynamics of an unknown LTI system through a direct, nonparametric representation. The proposed framework further decomposes this capability into internal and external informativity, which provides a structured way to assess whether a dataset is informative for direct behavioral characterization.
    
    \item We develop an internal Data Informativity Index (DII) to quantify internal informativity, i.e., whether the data-induced representation gives a unique and consistent response for a prescribed trajectory condition. The proposed internal DII can be computed directly from collected datasets, which provides a practical quantification under perturbations, rather than a binary condition.
    
    \item We develop an external DII to quantify external informativity, i.e., whether the collected trajectories sufficiently and robustly cover the admissible behavior space. By combining the internal and external DIIs, the proposed criterion contributes to distinguishing whether poor informativity is caused by insufficient behavioral coverage or excessive noise perturbation. This yields a practical and comprehensive assessment of finite noisy datasets for trajectory-based system characterization.
\end{enumerate}

The remainder of this paper is organized as follows. Section~\ref{sec:problem_setup} introduces the behavioral data-informativity formulation and states the main problems. Section~\ref{sec:main1_feasibility} decomposes the exact informativity criterion via internal uniqueness and external completeness. Section~\ref{sec:main2_internal} extends the internal informativity to noisy datasets through a normalized internal DII and perturbation analysis. Section~\ref{sec:main3_external} develops the external DII and introduces the comprehensive internal--external data informativity criterion.



\section{Preliminaries and Problem Formulation}
\label{sec:problem_setup}
\subsection{System Dynamics and Parametric Informativity}
Consider an unknown discrete-time LTI system, denoted by $\mathcal{S}$, governed by the following minimal input/output/state representation:
\begin{equation}
    \label{eq:sys}
    \begin{aligned}
        x(t+1) &= A_s x(t) + B_s u(t), \\
        y(t) &= C_s x(t) + D_s u(t),
    \end{aligned}
\end{equation}
where $x(t)\in\mathbb R^n$, $u(t)\in\mathbb R^m$, and $y(t)\in\mathbb R^p$ denote the state, input, and output, respectively. The minimal order of $\mathcal{S}$ is denoted by $n(\mathcal{S})$, while the system matrices $(A_s,B_s,C_s,D_s)$ are assumed as unknown.

In the traditional \textit{indirect} data-driven paradigm, data quality is often associated with the accuracy of an identified parametric model. For example, with full state measurements, i.e., $\mathcal{D}_{ixo} = \{u^d_{[0,T-1]}, x^{d}_{[0,T]}, y^d_{[0,T]}\}$, one may estimate a realization $(\hat A,\hat B,\hat C,\hat D)$ and evaluate the model-estimation error as follows: 
\begin{equation}
    \label{eq:sysid_regression}
    \begin{bmatrix} 
        \hat{A} & \hat{B} \\ 
        \hat{C} & \hat{D} 
    \end{bmatrix} \mathrel{\Bigg|} 
    \begin{bmatrix} 
        X_+ 
        \\ Y_- 
    \end{bmatrix} = 
    \begin{bmatrix} 
        \hat{A} & \hat{B} \\ 
        \hat{C} & \hat{D} 
    \end{bmatrix} 
    \begin{bmatrix} 
        X_- \\ 
        U_- 
    \end{bmatrix},
\end{equation}
where $U_- = u^d_{[0,T-1]}, X_{-} = x^d_{[0,T-1]}, X_{+}=x^{d}_{[1,T]}$ and $Y_{-}=y^{d}_{[0,T-1]}$, respectively.

Statistically, the intrinsic capability of this dataset to characterize the system dynamics can be quantified by using the FIM method \cite{hjalmarsson2005experiment,chaloner1995bayesian}. Translating this statistical concept into a deterministic algebraic framework, the traditional notion of data informativity can be formalized as follows:

\begin{definition}[Parametric Data Informativity]
\label{def:parametric_informativity}
Given full-state data $\mathcal{D}_{ixo}$ and an identified realization $(\hat A,\hat B,\hat C,\hat D)$, the parametric informativity of the dataset is associated with its ability to make the following realization error small:
\begin{equation} \label{eq:estimation_error}
    e_{\mathcal{D}} := \left\Vert \begin{bmatrix} \hat{A} & \hat{B} \\ \hat{C} & \hat{D} \end{bmatrix} - \begin{bmatrix} A_s & B_s \\ C_s & D_s \end{bmatrix} \right\Vert.
\end{equation}
\end{definition}
A small $e_{\mathcal D}$ indicates that the dataset contributes to the identification of an accurate system identification. 
\begin{remark}
    \label{rem:to_non_parametric}
    This parametric notion in Definition \ref{def:parametric_informativity} is not intrinsic when only input-output trajectories are available. Without state measurements, an identified realization is only defined up to a similarity transformation. Consequently, the direct algebraic difference between the identified matrices and the true matrices in \eqref{eq:estimation_error} is not coordinate-invariant. In other words, the same external input-output behavior may admit infinitely many equivalent internal realizations, making parametric deviation an ill-posed measure of data quality for input-output datasets.
\end{remark}

This observation motivates a behavioral and non-parametric viewpoint: instead of asking whether the dataset can accurately identify a particular state-space realization, we ask whether, and to what extent, the available finite input-output trajectories contain sufficient information to characterize the underlying LTI system at the behavioral level.

\subsection{Behavioral Trajectory Representation and Willems' Fundamental Lemma}
\label{subsec:behavioral_representation}

In behavioral systems theory, a dynamical system is characterized not primarily by a particular state-space realization, but by the set of all trajectories that are compatible with its dynamical laws \cite{markovsky2021behavioral}. In this viewpoint, the system dynamics are encoded by the admissible relations among measured variables over time. Therefore, for direct data-driven control, the central object is not an estimated model parameter but the trajectory space that can be represented by the collected data.

For the studied LTI system \eqref{eq:sys}, let $\mathscr{B}_L(\mathcal{S})$ denote the exact $L$-step input-output behavior of the true system $\mathcal{S}$. This behavior is the set of all length-$L$ input-output trajectories that can be generated by the system from an admissible initial state. Formally, we have:
\begin{equation}
    \mathscr{B}_L(\mathcal{S}) := \left\{ \begin{bmatrix} u \\ y \end{bmatrix} \in \mathbb{R}^{(m+p)L} \ \bigg| \ \exists x_0 \text{ satisfying Eq. } \eqref{eq:sys} \right\}.
    \label{eq:B_S}
\end{equation}
Thus, by definition, $\mathscr{B}_L(\mathcal{S})$ consists exactly of all dynamically admissible length $L$ input-output trajectories of $\mathcal{S}$. Although the system and hence its exact behavior are not assumed to be known, $\mathscr{B}_L(\mathcal{S})$ serves as the ground-truth behavioral object against which the representation induced by a finite dataset is defined and assessed.

From a behavioral viewpoint, the measured trajectories can be used to construct a finite-dimensional direct data-driven representation of $\mathscr{B}_L(\mathcal{S})$. Specifically, given a measured and finite input-output dataset $\mathcal{D}_{io}:=(u^d,y^d)$, the corresponding stacked Hankel matrix collects all length-$L$ input-output trajectory segments contained in the dataset \cite{coulson2022data}. Its column space represents the empirical behavior spanned by the collected trajectory. The key theoretical result that justifies this non-parametric representation is Willems' Fundamental Lemma \cite{willems2005note}, which relies on the classical PE condition.

\begin{definition}[Persistency of Excitation]
\label{def:pe}
A finite input sequence $u^d\in\mathbb{R}^{m\times T}$ is said to be persistently exciting of order $k$ if its depth-$k$ block Hankel matrix has full row rank, i.e.,
\begin{equation}
    \operatorname{rank}\big(\mathcal{H}_k(u^d)\big)=mk.
\end{equation}
\end{definition}

\begin{lemma}[Willems' Fundamental Lemma \cite{willems2005note}]
\label{lem:fundamental}
Suppose that the unknown LTI system $\mathcal{S}$ is controllable and observable. If the historical input sequence $u^d$ is persistently exciting of order $n+L$, then any finite input-output trajectory $\operatorname{col}(\bar u,\bar y)$ of length $L$ is a valid behavior of $\mathcal{S}$ if and only if there exists a coefficient vector $g\in\mathbb{R}^{T-L+1}$ such that:
\begin{equation}
    \begin{bmatrix}
        \bar u \\
        \bar y
    \end{bmatrix}
    =
    \begin{bmatrix}
        \mathcal{H}_L(u^d) \\
        \mathcal{H}_L(y^d)
    \end{bmatrix}g.
    \label{eq:fl}
\end{equation}
\end{lemma}

Lemma~\ref{lem:fundamental} establishes a bridge between the true behavior of the unknown system and the trajectory subspace generated by data. Under the minimal LTI prior and a sufficiently rich input (i.e., PE), the columns of the stacked Hankel matrix span the entire finite-horizon behavior of the system. 

Motivated by this result, we define the empirical behavior induced by the collected dataset as:
\begin{equation}
    \mathscr{B}_L(\mathcal{D}_{io}) := \operatorname{Im} \left( \begin{bmatrix} \mathcal{H}_L(u^d) \\ \mathcal{H}_L(y^d) \end{bmatrix} \right).
    \label{eq:B_D_io}
\end{equation}
Here, $\mathscr{B}_L(\mathcal{D}_{io})$ is a non-parametric, data-induced behavior set: it contains all length-$L$ trajectories that can be represented as linear combinations of the measured trajectory segments. When the conditions of Lemma~\ref{lem:fundamental} hold, this empirical behavior coincides with the true finite-horizon behavior $\mathscr{B}_L(\mathcal{S})$.

\subsection{Behavioral Data Informativity: Internal Uniqueness and External Completeness}
\label{subsec:data_informativity_decomposition}
Building upon the above behavioral trajectory representation, we now formalize the intrinsic capability of a finite input-output dataset $\mathcal{D}_{io}$ in characterizing trajectory behavior. 

Let $w:=\operatorname{col}(\bar{u},\bar{y})$ denote a length-$L$ input-output trajectory. For a prescribed trajectory partition, i.e., $w=\mathrm{col}(w_{\mathrm{c}},w_{\mathrm{r}})$, let $w_{\mathrm c}$ denote the prescribed condition and let $w_{\mathrm r}$ denote the response component to be characterized. For example, the prescribed condition can contain past input-output trajectories and future inputs (or outputs), while the response component may correspond to the future output (or input) trajectory. 

\begin{definition}[Exact Behavioral Data Informativity]
\label{def:ideal_informativity}
Consider a finite, noise-free dataset $\mathcal{D}_{io}$ and a trajectory-based direct data-driven representation. For any prescribed condition $\xi$, define the data-induced conditional response set as:
\begin{equation}
\mathscr{R}(\mathscr{B}_L(\mathcal{D}_{io})\mid \xi) := \left\{ w_{\mathrm r}\ \middle|\  w\in \mathscr{B}_L(\mathcal{D}_{io}), \ {w}_{\mathrm c}=\xi \right\}.
\label{eq_cond_respon}
\end{equation}
The dataset $\mathcal{D}_{io}$ is said to be exactly informative for direct behavioral representation if the following two conditions hold:
\vspace{-10pt}
\begin{subequations}
    \begin{align}
        &\mathscr{R}\left(\mathscr{B}_{L}(\mathcal{D}_{io})\mid w_{\mathrm c}\right)
        = \{w_{\mathrm r}\},
        \qquad
        \forall w\in \mathscr{B}_{L}(\mathcal{D}_{io})  \label{eq:behaviora_equivalence_internal} \\
        &\mathscr{B}_L(\mathcal{D}_{io})
        \equiv  \mathscr{B}_L(\mathcal{S}), \label{eq:behaviora_equivalence_external}
    \end{align}
    \label{eq:behavior_equivalence}%
\end{subequations}%
\end{definition}%

\vspace{-15pt}
Definition~\ref{def:ideal_informativity} provides an ideal benchmark for assessing behavioral data informativity, including two coupled requirements, which motivate the internal and external informativity definition developed below.

\begin{definition}[Internal and external data informativity]
\label{def:internal_external_informativity}
The behavioral data informativity is decomposed into two complementary components:
\begin{enumerate}
\item \emph{Internal data informativity}, later quantified by $\mathcal{I}^{i}(\mathcal{D}_{io})$, requires the data-induced representation to assign a unique and consistent response component to each admissible prescribed trajectory condition;
\item \emph{External data informativity}, later quantified by $\mathcal{I}^{e}(\mathcal{D}_{io})$, requires the data-induced behavior to sufficiently and robustly cover the admissible finite-horizon behavior, or the prescribed-condition space required for direct behavioral representation.
\end{enumerate}
A dataset is fully informative in the ideal sense of Definition~\ref{def:ideal_informativity} only when these two requirements hold simultaneously.
\end{definition}

\subsection{Problem Formulation}
\label{subsec:problem_formulation}
The above decomposition clarifies the role and limitation of classical behavioral results. Willems' Fundamental Lemma and its extensions provide exact representation guarantees for noise-free LTI systems when the input is sufficiently exciting and the horizon conditions are satisfied~\cite{willems2005note,van2020willems,markovsky2021behavioral}.
However, these requirements either rely on prior system knowledge, such as the system lag, controllability, and observability, or appear as binary conditions, such as exact persistency of excitation and exact rank satisfaction. As a result, they do not directly answer the central question considered in this paper: given only a finite input-output dataset collected from an unknown LTI system, can we determine directly from the data whether, and to what extent, the induced trajectory representation can characterize the relevant system behavior?

This question is challenging because data informativity must be assessed from the collected trajectories themselves, rather than from an identified model or inaccessible system priors. Motivated by these considerations, this paper addresses the following three problems.

\begin{problem}[Data-dependent certificate for exact internal informativity]
\label{prob:1}
Given a finite, noise-free input-output dataset collected from an unknown LTI system, develop a purely data-dependent algebraic criterion to determine whether the induced trajectory representation satisfies the internal uniqueness requirement without system priors, while remaining consistent with the classical conditions.
\end{problem}

\begin{problem}[Computable internal informativity index under noise]
\label{prob:2}
In practical settings, measurement noise perturbs the trajectory datasets and destroys the exact algebraic relations required by a noise-free representation. Develop a normalized and computable internal DII that quantifies how well the collected data preserves internal response uniqueness under such perturbations.
\end{problem}

\begin{problem}[External informativity for completeness and robustness]
\label{prob:3}
Even when internal uniqueness is satisfied, the collected trajectory may still fail to sufficiently cover system behaviors that are not well represented in the measured data. Develop a computable external DII to quantify behavioral coverage and numerical robustness. Further, a comprehensive data informativity criterion should be integrated for assessing practical datasets, so as to distinguish whether poor informativity is mainly due to insufficient behavioral coverage or perturbation-induced degradation.
\end{problem}

Problems~\ref{prob:1}--\ref{prob:3} provide a layered formulation of the main objective of this paper. Problem~\ref{prob:1} identifies the exact internal prerequisite for unique behavioral continuation. Problem~\ref{prob:2} relaxes this prerequisite into a practical index for perturbed data. Problem~\ref{prob:3} complements internal uniqueness by assessing whether the dataset provides sufficient behavioral coverage and by diagnosing whether poor informativity arises from insufficient coverage or noise perturbations. Together, these problems translate the ideal behavioral equivalence in \eqref{eq:behavior_equivalence} into computable data-dependent criteria for evaluating the capability of finite input-output data in trajectory-based direct representation.

\section{Main Results I: Exact Internal Informativity}
\label{sec:main1_feasibility}
This section addresses Problem~\ref{prob:1} by developing a purely data-dependent criterion for the exact prerequisite of trajectory-based system characterization, without requiring explicit knowledge of the system matrices, the system lag, or the PE order.
In particular, we first rewrite the trajectory-based direct representation as an algebraic data-induced equation and formulate internal consistency as prediction invariance. Subsequently, we connect this prediction invariance to the classical behavioral conditions, showing that it complements the external completeness guaranteed by the PE condition and that the two jointly establish exact data informativity. Finally, we provide an exact, data-dependent, and computable criterion for directly assessing this property from the collected noise-free data.

\subsection{Algebraic Well-Posedness of the Data-Induced Equation}
\label{subsec:algebraic_wellposedness}
Recall that, in trajectory-based direct data-driven representation, a candidate trajectory is generated as a linear combination of previously measured trajectories. For predictive-control formulations such as DeePC, the Hankel matrices are partitioned according to the initialization horizon $T_{\mathrm{ini}}$ and the future horizon $T_f$, with $L=T_{\mathrm{ini}}+T_f$ \cite{coulson2019data}:

\begin{equation}
    \mathcal{H}_L(u^d)=
    \begin{bmatrix}
        U_p\\
        U_f
    \end{bmatrix},\qquad
    \mathcal{H}_L(y^d)=
    \begin{bmatrix}
        Y_p\\
        Y_f
    \end{bmatrix}.
    \label{eq:hankel_partition_main1}
\end{equation}
Given a measured past trajectory $(u_{\mathrm{ini}},y_{\mathrm{ini}})$ and a planned future input $u_f$, the future output $y_f$ is obtained from a coefficient vector $g$ satisfying the data-consistency constraints.

For the subsequent algebraic analysis, we express the data-induced trajectory representation, i.e., the fundamental lemma in \eqref{eq:fl}, into the following algebraic form:
\begin{equation}
    \underbrace{\begin{bmatrix}
        U_p\\
        Y_p\\
        U_f
    \end{bmatrix}}_{=: \mathrm{A}}
    g =
    \underbrace{\mathrm{col}(u_{\mathrm{ini}},y_{\mathrm{ini}},u_f)}_{=:w_{\mathrm c}},
    \qquad
    \underbrace{Y_f}_{=:\overline{\mathrm{A}}}\,g =
    \underbrace{y_f}_{=:w_{\mathrm r}}.
    \label{eq:AAg_bbbar}
\end{equation}
Here, $\mathrm{A}$ indicates a prescribed condition matrix, $\overline{\mathrm{A}}$ indicates the response data matrix, $w_{\mathrm c}$ is the prescribed trajectory condition, and $w_{\mathrm r}$ is the behavior component to be characterized. 
Although \eqref{eq:AAg_bbbar} is written using the DeePC past--future partition, the subsequent analysis concerns the algebraic structure of the trajectory representation itself rather than a particular control cost or optimization formulation.

For a given feasible condition $w_{\mathrm c}\in\mathrm{Im}(\mathrm{A})$, the set of all coefficient vectors consistent with the data equation is:
\begin{equation}
    \mathcal{G}(w_{\mathrm c}) := \{\, g\in\mathbb{R}^{T-L +1}\;|\;\mathrm{A}g=w_{\mathrm c}\,\}.
\label{eq:G_set}
\end{equation}
Since $\mathrm{A}$ is often wide and rank-deficient in trajectory-based representations, $\mathcal{G}(w_{\mathrm c})$ may contain multiple feasible coefficient vectors. Therefore, a basic well-posedness requirement is that the prediction $\overline{\mathrm{A}}g$ be invariant over $\mathcal{G}(w_{\mathrm c})$ whenever the affine solution set is not a singleton (i.e., $\operatorname{card}(\mathcal{G}(w_{\mathrm c}))>1$), indicating the induced behavior $w_{\mathrm r}$ must be uniquely characterized.
This leads to the following definition.

\begin{definition}[Prediction Invariance]
\label{def:internal_consistency}
The pair $(\mathrm{A},\overline{\mathrm{A}})$ is said to satisfy exact internal informativity (or prediction invariance) if for every $w_{\mathrm c}\in\mathrm{Im}(\mathrm{A})$ and every $g_1,g_2\in\mathcal{G}(w_{\mathrm c})$, it holds that: 
\begin{equation}
\overline{\mathrm{A}}g_1=\overline{\mathrm{A}}g_2.
\label{eq:prediction_invariance}
\end{equation}
\end{definition}

Definition~\ref{def:internal_consistency} means that the data-induced behavior is uniquely determined by the prescribed trajectory condition, even when the trajectory-combination coefficient is non-unique. Thus, prediction invariance characterizes the algebraic well-posedness of the data-induced mapping from $w_{\mathrm c}$ to $w_{\mathrm r}$.

\begin{proposition}[Nullspace Characterization of Prediction Invariance]
\label{prop:nullspace_inclusion_invariance}
The data-induced equation associated with $(\mathrm{A},\overline{\mathrm{A}})$ satisfies prediction invariance in Definition~\ref{def:internal_consistency} if and only if:
\begin{equation}
\mathcal{N}(\mathrm{A}) \subseteq \mathcal{N}(\overline{\mathrm{A}}).
\label{eq:nullspace_inclusion}
\end{equation}
\end{proposition}

\begin{proof}
($\Rightarrow$) Take any $v\in\mathcal{N}(\mathrm{A})$, i.e., $\mathrm{A}v=\mathbf{0}$. For any $w_{\mathrm c}\in\mathrm{Im}(\mathrm{A})$ and any $g\in \mathcal{G}(w_{\mathrm c})$, we have $\mathrm{A}(g+v)=\mathrm{A}g=w_{\mathrm c}$. Thus $g$ and $g+v$ are both feasible coefficient vectors for the same prescribed condition. By prediction invariance, $ \overline{\mathrm{A}}(g+v)=\overline{\mathrm{A}}g$, which implies $\overline{\mathrm{A}}v=\mathbf{0}$.  Therefore $v\in\mathcal{N}(\overline{\mathrm{A}})$, and hence $\mathcal{N}(\mathrm{A})\subseteq\mathcal{N}(\overline{\mathrm{A}})$.

($\Leftarrow$) Let $w_{\mathrm c}\in\mathrm{Im}(\mathrm{A})$ and $g_1,g_2\in\mathcal{G}(w_{\mathrm c})$. Then $\mathrm{A}(g_1-g_2)=\mathbf{0}$, so $g_1-g_2\in\mathcal{N}(\mathrm{A})$. 
By \eqref{eq:nullspace_inclusion}, $g_1-g_2\in\mathcal{N}(\overline{\mathrm{A}})$, which gives $\overline{\mathrm{A}}g_1=\overline{\mathrm{A}}g_2$. Therefore, prediction invariance holds.
\end{proof}

Proposition~\ref{prop:nullspace_inclusion_invariance} is purely algebraic and data-dependent. It does not invoke any property of $\mathcal{S}$, e.g., system matrices, system order, or system lag. It reveals that the degrees of freedom in the coefficient vector $g$ (the directions in $\mathcal{N}(\mathrm{A})$) must be \emph{dynamically silent} in the sense that they cannot affect the predicted output, which is exactly captured by the nullspace inclusion \eqref{eq:nullspace_inclusion}.

\begin{remark}
    \label{rem:trivial_nullspace}
    The effectiveness of \eqref{eq:nullspace_inclusion} relies on the algebraic well-posedness of the DeePC data equation. Specifically, the requirement for prediction invariance is meaningful only when the affine solution set is not a singleton ($\operatorname{card}(\mathcal{G}(w_{\mathrm c}))>1$), which equates to $\mathrm{A}$ having a non-trivial nullspace, i.e., $\mathcal{N}(\mathrm{A}) \neq \{0\}$. If $\mathcal{N}(\mathrm{A}) = \{0\}$, \eqref{eq:nullspace_inclusion} becomes trivially true.
\end{remark}

\subsection{From Prediction Invariance to Exact Data Informativity}
\label{subsec:invariance_to_behavior}
We now relate the algebraic condition \eqref{eq:nullspace_inclusion} to the behavioral data-informativity benchmark introduced in Definition~\ref{def:ideal_informativity}. The central point is that exact data informativity consists of two distinct requirements. 
First, the data-induced representation must be internally consistent. Second, the collected trajectories must be externally complete. The nullspace inclusion \eqref{eq:nullspace_inclusion} addresses the internal requirement, whereas external completeness is classically associated with Willems' Fundamental Lemma and PE condition.

\subsubsection{Necessity of prediction invariance}
\label{subsubsec:necessity_beh_to_invariance}
For a past--future trajectory representation, exact data-based characterization should not allow the same prescribed past trajectory and future input to generate multiple incompatible future outputs. This internal prerequisite is precisely captured by prediction invariance.
\begin{equation}
\mathscr{R}\left(
\mathscr{B}_{L}(\mathcal{D}_{io})
\mid w_{\mathrm c}
\right)
=
\left\{
\overline{\mathrm{A}}g
\middle|
\mathrm{A}g=w_{\mathrm c}
\right\}.
\label{eq}
\end{equation}
Consequently, this conditional response set is a singleton for every feasible $w_{\mathrm c}$ if and only if the response is invariant with respect to the choice of the feasible coefficient vector $(g)$. By Proposition~\ref{prop:nullspace_inclusion_invariance}, this is further equivalent to $\mathcal N(\mathrm A)\subseteq\mathcal N(\overline{\mathrm A})$. Hence, prediction invariance is equivalent to \emph{exact internal informativity}.

\begin{remark}[Uniqueness is not completeness]
\label{rem:uniqueness_not_completeness}
The nullspace inclusion is an internal condition: it guarantees that the response is uniquely determined for every feasible prescribed condition $w_{\mathrm c}\in\operatorname{Im}(\mathrm A)$. However, it does not guarantee that every admissible trajectory $w_{\mathrm{c}}$ from the true system $\mathscr{B}_L(\mathcal{S})$ belongs to $\mathscr{B}_L(\mathcal{D}_{io})$. Therefore, the data-induced representation may be internally well defined but externally incomplete.
\end{remark}

\begin{example}[A simple counterexample]
\label{rem:degenerate_counterexample}
Consider the degenerate dataset of system $\mathcal{S}$, i.e., $U_p=\mathbf{0}_{mT_{\mathrm{ini}}\times (T-L+1)}, Y_p=\mathbf{0}_{pT_{\mathrm{ini}}\times (T-L+1)}, U_f=\mathbf{0}_{mT_f\times (T-L+1)}, Y_f=\mathbf{0}_{pT_f\times (T-L+1)}$, so that $\mathrm{A}=\mathbf{0}_{(mL+pT_{\mathrm{ini}})\times (T-L+1)}$ and $\overline{\mathrm{A}}=\mathbf{0}_{pT_f \times (T-L+1)}$. Then $\mathcal{N}(\mathrm{A})=\mathbb{R}^{T-L+1}$ and $\mathcal{N}(\overline{\mathrm{A}})=\mathbb{R}^{T-L+1}$, so the nullspace inclusion \eqref{eq:nullspace_inclusion} holds trivially. 

However, the data-induced behavior $\mathscr{B}_L(\mathcal{D}_{io})$ contains only the zero trajectory and therefore cannot represent the behavior  $\mathscr{B}_L(\mathcal{S})$ of any nontrivial system. This shows that internal uniqueness alone cannot imply external completeness.
\end{example}

\subsubsection{Sufficiency under external completeness}
\label{subsubsec:sufficiency}

To make prediction invariance certify behavioral equivalence over all admissible trajectories (i.e., $\forall \mathrm{col}\left(w_\mathrm{c},w_\mathrm{r}\right) \in \mathscr{B}_{L}(\mathcal{S})$), we must ensure that the dataset is \emph{externally complete}, i.e., it spans the true length-$L$ behavior.

In the classical noise-free behavioral setting, exact past--future trajectory representation is established under structural and excitation assumptions. In particular, Willems' Fundamental Lemma requires the unknown system to admit a minimal LTI realization, i.e., the realization is both controllable and observable, and the historical input is persistently exciting of a sufficiently high order. For past--future prediction, the initialization horizon is also required to be sufficiently long relative to the system lag (i.e., $T_{\mathrm{ini}} \geq \ell (\mathcal{S})$) \cite{coulson2019data}. These classical requirements are formalized as follows.

\begin{remark}[External Completeness (LTI prior and PE)]
\label{rem:PE_completeness}
The unknown system $\mathcal{S}$ is minimal and LTI (indicating controllable and observable), and the historical input $u^d$ is persistently exciting of order $n+L$.
\end{remark}
\begin{remark}[Initialization Horizon]
\label{rem:Tini}
The initialization horizon satisfies $T_{\mathrm{ini}} \ge \ell(\mathcal{S})$.
\end{remark}

Remark~\ref{rem:PE_completeness} is the classical route to external behavioral completeness: under the minimal LTI prior and PE, the collected trajectories span the length-$L$ behavior of the system. While Remark~\ref{rem:Tini} is related to internal unique continuation in past--future prediction, since a sufficiently long past window is needed to determine the future response uniquely.
\begin{remark}
    For LTI systems, when system priors such as the lag $\ell(\mathcal S)$ and observability are unavailable, $\mathcal{N}(\mathrm{A}) \subseteq \mathcal{N}(\overline{\mathrm{A}})$ acts as a sufficient data-dependent certificate for this uniqueness. Conversely, when the external excitation requirement is satisfied, violating this condition indicates an insufficient initialization horizon or a lack of observability from the selected input--output variables. This property enables practical diagnosis of unknown LTI systems directly from collected trajectory data.
    \label{rem:nullspace_certificate}
\end{remark}

\begin{theorem}[Exact Data Informativity]
\label{thm:feasibility_decomposition}
Consider a finite noise-free dataset $\mathcal{D}_{io}$ generated by an unknown LTI system, and construct data-induced matrices $(\mathrm{A},\overline{\mathrm{A}})$ as in \eqref{eq:AAg_bbbar}. Then the following statements hold.
\begin{enumerate}
    \item[(a)] (\emph{Necessity}) If the data-induced representation is internally unique, i.e., $\mathscr{R}\left(\mathscr{B}_{L}(\mathcal{D}_{io})\mid w_{\mathrm c}\right) = \{w_{\mathrm r}\}, ~\forall w_{\mathrm{c}} \in \mathrm{Im(A)}$, then $\mathcal{N}(\mathrm{A}) \subseteq \mathcal{N}(\overline{\mathrm{A}})$.
    \item[(b)] (\emph{Sufficiency under external completeness}) Suppose $\mathcal{D}_{io}$ is externally complete over the horizon $L$, i.e., the PE condition holds (no minimal guarantees), every trajectory $w\in\mathscr{B}_L(\mathcal{S})$ can be represented by some coefficient vector $g$ with \eqref{eq:AAg_bbbar}. If \eqref{eq:nullspace_inclusion} holds, the trajectory $\mathcal{D}_{io}$ is internally informative for all admissible trajectories of $\mathcal S$, including trajectories not explicitly observed in the collected data.
\end{enumerate}
\end{theorem}

\begin{proof}
    \emph{Proof of (a):} This necessity direction is established in Proposition~\ref{prop:nullspace_inclusion_invariance}, which demonstrates from an algebraic perspective that the internal uniqueness (or prediction invariance) inherently enforces the nullspace inclusion. 
    
    \emph{Proof of (b):} By external completeness (guaranteed by PE condition and the LTI prior), for any admissible trajectory $\operatorname{col}(w_{\mathrm c},w_{\mathrm r})\in \mathscr B_L(\mathcal S)$, there exists at least one coefficient vector ($g_1$) such that $\mathrm A g_1=w_{\mathrm c},  \overline{\mathrm A}g_1=w_{\mathrm r}$. Let $(g_2)$ be any other coefficient vector satisfying the same prescribed condition, i.e., $\mathrm A g=w_{\mathrm c}$. Then, $\mathrm A(g_1-g_2)=0$, and hence $(g_1-g_2\in\mathcal N(\mathrm A))$. Since $\mathcal N(\mathrm A)\subseteq\mathcal N(\overline{\mathrm A})$, we have $(g_1-g_2\in\mathcal N(\overline{\mathrm A}))$, which gives $\overline{\mathrm A}g=\overline{\mathrm A}g_0=w_{\mathrm r}$. Therefore, all data-induced representations of the same prescribed trajectory $(w_{\mathrm c})$ produce the same response $(w_{\mathrm r})$. Thus, the dataset is internally informative for every admissible trajectory of $(\mathcal S)$.

Combining the external completeness provided by the PE condition and the uniqueness provided by the nullspace inclusion, we seamlessly conclude the exact data informativity. 
\end{proof}

\begin{remark}[Completeness alone is not informativity]
\label{rem:coverage_alone_not_informativity}
External completeness alone does not guarantee meaningful data informativity. A significantly noisy trajectory matrix may become full row rank and algebraically represent many trajectories, even though these trajectories are not generated by the true system, and the associated response may be non-unique for a prescribed condition. Thus, the external completeness must be interpreted together with the internal uniqueness.
\end{remark}

Therefore, Theorem~\ref{thm:feasibility_decomposition}, together with Remark~\ref{rem:nullspace_certificate}, clarifies the decomposition of exact data informativity in the noise-free LTI setting. Particularly, under the LTI prior, the nullspace inclusion ensures internal uniqueness, while the PE condition provides the classical route to external behavioral completeness. When both conditions are satisfied, they jointly serve as operational substitutes for otherwise unavailable classical priors, such as an explicit state-space realization, controllability/observability information, and the system lag.

\subsection{Data-dependent and Computable Criterion for Exact Internal Informativity}
\label{subsec:computable_feasibility}
The preceding subsection establishes exact data informativity through the combination of internal uniqueness and external completeness. For the external component, the PE requirement can be verified through a data-dependent full-row rank condition of the input Hankel matrix. 
In contrast, although the internal condition $\mathcal{N}(\mathrm{A})\subseteq\mathcal{N}(\overline{\mathrm{A}})$ is also constructed entirely from data matrices, it is still expressed as an abstract subspace-inclusion relation. 

To obtain a directly tractable criterion, we translate this geometric condition into a projection-based algebraic metric.
Let $Q_{\mathrm{A}}\in\mathbb{R}^{(T-L+1)\times d_{\mathrm{A}}}$ and $Q_{\overline{\mathrm{A}}}\in\mathbb{R}^{(T-L+1)\times d_{\overline{\mathrm{A}}}}$ denote matrices whose columns form orthonormal bases of $\mathcal{N}(\mathrm{A})$ and $\mathcal{N}(\overline{\mathrm{A}})$, respectively, such that,
\begin{equation}
    \mathrm{Im}(Q_{\mathrm{A}}) = \mathcal{N}(\mathrm{A}), \quad 
    \mathrm{Im}(Q_{\overline{\mathrm{A}}}) = \mathcal{N}(\overline{\mathrm{A}}),
\end{equation}
where $Q_{\mathrm{A}}^\top Q_{\mathrm{A}} = I$ and $Q_{\overline{\mathrm{A}}}^\top Q_{\overline{\mathrm{A}}} = I$; $d_{\mathrm{A}}:=\dim\mathcal{N}(\mathrm{A})$ and $d_{\overline{\mathrm{A}}}:=\dim\mathcal{N}(\overline{\mathrm{A}})$.

The orthogonal projector onto $\mathcal{N}(\overline{\mathrm{A}})$ is:
\begin{equation}
\mathsf{P}_{\mathcal{N}(\overline{\mathrm{A}})} := Q_{\overline{\mathrm{A}}}Q_{\overline{\mathrm{A}}}^{\top}.
\label{eq:proj_NAbar}
\end{equation}
Note that $\mathsf{P}_{\mathcal{N}(\overline{\mathrm{A}})} \in \mathbb{R}^{(T-L+1)\times(T-L+1)}$ is an orthogonal projector in the coefficient space, and should not be confused with the identity relation $Q_{\overline{\mathrm{A}}}^{\top}Q_{\overline{\mathrm{A}}}=I_{d_{\overline{\mathrm{A}}}}$, which only reflects the orthonormality of the chosen basis.

\begin{proposition}
\label{prop:projection_test_feasibility}
The nullspace inclusion $\mathcal{N}(\mathrm{A})\subseteq \mathcal{N}(\overline{\mathrm{A}})$ holds if and only if:
\begin{equation}
    \left(I -\mathsf{P}_{\mathcal{N}(\overline{\mathrm{A}})} \right)Q_{\mathrm{A}} = \mathbf{0}.
    \label{eq:proj_residual_zero}
\end{equation}
Equivalently, we define the Internal \textbf{Data Informativity Index (DII)} by calculating its Frobenius norm, as follows:
\begin{equation}
    \mathcal{I}^{i}(\mathcal{D}_{io}) :=\left\|\left(I -\mathsf{P}_{\mathcal{N}(\overline{\mathrm{A}})} \right)Q_{\mathrm{A}}\right\|_F.
    \label{eq:proj_residual_norm_zero}
\end{equation}
\end{proposition}

\begin{proof}
($\Rightarrow$) Suppose that $\mathcal{N}(\mathrm{A})\subseteq \mathcal{N}(\overline{\mathrm{A}})$. Since the columns of $Q_{\mathrm{A}}$ form an orthonormal basis of $\mathcal{N}(\mathrm{A})$, every column of $Q_{\mathrm{A}}$ belongs to $\mathcal{N}(\overline{\mathrm{A}})$. Hence these columns are invariant under the orthogonal projector onto $\mathcal{N}(\overline{\mathrm{A}})$, which gives \eqref{eq:proj_residual_zero}.

($\Leftarrow$) Suppose that \eqref{eq:proj_residual_zero} holds. Then $\mathsf{P}_{\mathcal{N}(\overline{\mathrm{A}})}Q_{\mathrm{A}}=Q_{\mathrm{A}}$,
which implies that $\mathsf{P}_{\mathcal{N}(\overline{\mathrm{A}})}q=q$
for every basis vector $q$ of $\mathcal{N}(\mathrm{A})$. Hence every basis vector of $\mathcal{N}(\mathrm{A})$ belongs to $\mathcal{N}(\overline{\mathrm{A}})$, implying $\mathcal{N}(\mathrm{A})\subseteq \mathcal{N}(\overline{\mathrm{A}})$.
\end{proof}

Here, we illustrate how the proposed projection-based criterion, together with the classical rank analysis, provides a data-dependent route to addressing Problem~\ref{prob:1}.
\begin{example}
    \label{exam:exact_informativity}
    Consider the following SISO discrete-time LTI system:
    \begin{equation}
        A_{s}=\begin{bmatrix}-0.5 & 1\\ 0 & -1\end{bmatrix}, 
        B_{s}=\begin{bmatrix}0\\ 1\end{bmatrix}, 
        C_{s}=\begin{bmatrix}1 & 0\end{bmatrix}, 
        D_{s}=0.
        \label{eq:SISO_LTI_system}
    \end{equation}

    Starting from the initial state $x(0)=[1, -1]^{\top}$, we collect a finite, noise-free dataset $\mathcal{D}_{io} = (u^d_{[0,T-1]}, y^d_{[1,T]})$ of length $T=7$. The explicitly generated trajectories are:
    \begin{equation*}
    \begin{aligned}
        u^d &= \begin{bmatrix}
            -2 & 2  & 4  & -2   & -1    & 4     & 1
        \end{bmatrix}, \\
        y^d &= \begin{bmatrix}
            -3 & 1.5 & 1.25 & 1.375 & -4.6875 & 5.3438 & -1.6719
        \end{bmatrix}.
    \end{aligned}
    \end{equation*}
    We form the Hankel matrices for two choices of horizons:
    \begin{itemize}
    \item Case~1: $T_{\mathrm{ini}}=1$ and $T_f=2$ (thus $L=3$),
    \item Case~2: $T_{\mathrm{ini}}=2$ and $T_f=1$ (thus $L=3$),
    \end{itemize}
    For both cases, the same input trajectory satisfies the full-row-rank condition. Then, we evaluate the exact internal informativity $\mathcal{I}^{i}(\mathcal{D}_{io})$ defined in Proposition \ref{prop:projection_test_feasibility}. 
    
    In {Case 1}, we have $\mathcal{I}^{i}(\mathcal{D}_{io}) = 0.0454 > 0$, indicating that the exact nullspace inclusion is violated. Hence, the induced trajectory representation is not exactly internally informative. In {Case 2}, the computed index vanishes identically, yielding $\mathcal{I}^{i}(\mathcal{D}_{io}) = 0$. This confirms that the geometric nullspace inclusion holds, indicating that the data-induced representation is internally unique. And such result is consistent with the classical interpretation, i.e., $T_{\mathrm{ini}} \geq \ell(\mathcal{S}) = 2$.
\end{example}

Example~\ref{exam:exact_informativity} demonstrates that exact informativity can be assessed directly from data in the noise-free setting. The full-row-rank condition verifies external excitation, while $\mathcal I^i(\mathcal D_{io})$ characterizes internal uniqueness under a prescribed past--future partition. Moreover, evaluating the internal DII for increasing $T_{\mathrm{ini}}$ allows the system lag to be inferred as the smallest horizon for which internal uniqueness is achieved, thereby providing a data-dependent criterion for selecting $T_{\mathrm{ini}}$ in DeePC. Therefore, Problem~\ref{prob:1} is addressed.

\section{Main Results II: Normalized Internal Data Informativity Index for Noisy Data}
\label{sec:main2_internal}

In Main Results I, the exact internal data informativity is characterized through the nullspace inclusion condition $\mathcal{N}(\mathrm{A}) \subseteq \mathcal{N}(\overline{\mathrm{A}})$, which provides a binary and data-dependent certificate in the noise-free setting. In practice datasets, however, the trajectory data matrices are inevitably affected by measurement noise. The perturbation distorts the nullspace geometry and makes the exact inclusion either unattainable or numerically fragile. Hence, exact nullspace inclusion is generally too fragile to serve as a practical criterion for noisy data.

This section addresses Problem~\ref{prob:2} by developing a non-binary and normalized internal data informativity index for noisy datasets. The goal is to quantify how well a noisy data-induced representation preserves the internal uniqueness. 

\subsection{Noisy Data and Practical Challenges}
\label{subsec:noisy_model}
Let $\mathcal{D}_{io}^{\mathrm n}$ denote a noisy input-output dataset collected from the unknown system $\mathcal S$. Instead of committing to a particular noise source, we consider the induced perturbations directly at the level of the trajectory data matrices:
\begin{equation}
\mathcal{H}_L(y^{\mathrm{n}})=
    \begin{bmatrix}
    Y_p^{\mathrm{n}}\\
    Y_f^{\mathrm{n}}
    \end{bmatrix}, \qquad
\mathcal{H}_L(u)=
    \begin{bmatrix}
    U_p^{\mathrm{n}}\\
    U_f^{\mathrm{n}}
    \end{bmatrix}.
\label{eq:hankel_noisy}
\end{equation}
Accordingly, the noisy data-induced matrices are defined as:
\begin{equation}
\mathrm{A}^{\mathrm{n}} :=
    \begin{bmatrix}
        U_p^{\mathrm{n},\top} & 
        Y_p^{\mathrm{n},\top} &
        U_f^{\mathrm{n,\top}}
    \end{bmatrix}^{\top}, \qquad
\overline{\mathrm{A}}^{\mathrm{n}} := Y_f^{\mathrm{n}}.
\label{eq:A_Abar_noisy}
\end{equation}

For notational convenience, the noisy and noise-free data matrices are related through the additive perturbation matrix:
\begin{equation}
    \label{eq:data_matrices_noise}
    \mathrm{A}^{\mathrm{n}} = \mathrm{A} + W_{\mathrm{A}}, \qquad \overline{\mathrm{A}}^{\mathrm{n}} = \overline{\mathrm{A}} + W_{\overline{\mathrm{A}}}.
\end{equation}
where $W_{\mathrm A}$ and $W_{\overline{\mathrm A}}$ collect the perturbations induced by measurement noises. 

In the noise-free case, exact internal informativity is equivalent to $\mathcal{N}(\mathrm{A})\subseteq \mathcal{N}(\overline{\mathrm{A}})$. However, in the presence of noise, this strict exact condition generally fails for three reasons. First, exact inclusion is rarely satisfied under generic perturbations, even when the underlying noise-free representation is internally informative. Second, small perturbations may lift zero singular values and change the algebraic nullspace dimensions, making the exact nullspaces numerically unstable. Third, the raw projection residual \eqref{eq:proj_residual_norm_zero} accumulates errors over all evaluated nullspace directions and is therefore dimension-dependent.

To address the instability of exact algebraic nullspaces, we use effective numerical nullspaces based on a truncated singular value decomposition.

\begin{remark}[Numerical rank and effective nullspaces]
\label{rem:numerical_nullspace}
For a noisy matrix $M^{\mathrm n}=U\Sigma V^\top$ and a prescribed threshold $\tau>0$, the numerical nullspace $\mathcal{N}(M^{\mathrm n})$ is defined as the subspace spanned by the right singular vectors associated with singular values no larger than $\tau$. Unless otherwise stated, $\mathcal{N}(\mathrm{A}^{\mathrm n})$ and $\mathcal{N}(\overline{\mathrm{A}}^{\mathrm n})$ are interpreted in this effective numerical sense.
\end{remark}

Let $Q_{\mathrm{A}^{\mathrm{n}}}$ and $Q_{\overline{\mathrm{A}}^{\mathrm{n}}}$ denote orthonormal basis matrices for $\mathcal{N}(\mathrm{A}^{\mathrm{n}})$ and $\mathcal{N}(\overline{\mathrm{A}}^{\mathrm{n}})$, respectively. The raw projection residual inherited from Main Results I is:
\begin{equation}
\mathcal{I}^{i}\left(\mathcal{D}^{\,\mathrm{n}}_{io}\right) :=
\Big \Vert \left(I-\mathsf{P}_{\mathcal{N}(\overline{\mathrm{A}}^{\mathrm{n}})}\right)Q_{\mathrm{A}^{\mathrm{n}}} \Big \Vert_F.
\label{eq:residual_def}
\end{equation}
where $\mathsf{P}_{\mathcal{N}(\overline{\mathrm{A}}^{\mathrm n})} :=Q_{\overline{\mathrm{A}}^{\mathrm n}}Q_{\overline{\mathrm{A}}^{\mathrm n}}^{\top}$.
This quantity measures how far the effective nullspace of $\mathrm A^{\mathrm n}$ is from being contained in the effective nullspace of $\overline{\mathrm A}^{\mathrm n}$.

\begin{remark}[Dimension dependence of the raw $\mathcal{I}^i(\mathcal{D}_{io}^{\mathrm{n}})$]
    Although \eqref{eq:residual_def} provides a computable measure of internal-inclusion violation, its value is an accumulated residual. Since the Frobenius norm sums the projection error over all basis directions in $(\mathcal{N}(\mathrm A^{\mathrm n}))$, the raw index $\mathcal{I}^i(\mathcal{D}_{io}^{\mathrm{n}})$ is affected not only by the noise level but also by the dimension of the data-induced matrices. In particular, its value is not bounded by a fixed scale and may increase when the horizon or the number of noisy trajectory constraints increases. 
\end{remark}

This motivates a normalized internal DII that converts the accumulated residual into a bounded averaged residual per free coefficient direction. The resulting index is intended to provide a more practical reference for assessing approximate internal informativity under noisy data.

\subsection{Normalized Internal Data Informativity for Noisy Data}
\label{subsec:DII_int_def}
To obtain a bounded and practically interpretable measure, we now define a normalized internal informativity index. Let
\begin{equation}
    d_{\mathrm A}^{\mathrm n}:=
    \dim\mathcal{N}(\mathrm{A}^{\mathrm n}).
\end{equation}
We focus on the nontrivial case $d_{\mathrm A}^{\mathrm n}>0$, where the coefficient vector $g$ may be non-unique and internal ambiguity can arise. If $d_{\mathrm A}^{\mathrm n}=0$, then the feasible coefficient vector is unique whenever $\mathrm A^{\mathrm n}g=w_{\mathrm c}$ is solvable, and there is no internal ambiguity associated with the nullspace of $\mathrm A^{\mathrm n}$.

\begin{proposition}
\label{prop:DII_int}
Given a noisy dataset $\mathcal{D}^{\,\mathrm{n}}_{io}$ and its induced matrices $(\mathrm{A}^{\mathrm{n}},\overline{\mathrm{A}}^{\mathrm{n}})$ in \eqref{eq:A_Abar_noisy}, the normalized internal DII can be calculated as:
\begin{equation}
\bar{\mathcal{I}}^{i}\!\left(\mathcal{D}^{\,\mathrm{n}}_{io}\right)
:=
\frac{\left\| \left(I-\mathsf{P}_{\mathcal{N}(\overline{\mathrm{A}}^{\mathrm{n}})}\right)Q_{\mathrm{A}^{\mathrm{n}}}
\right\|_F}{\left\|Q_{\mathrm{A}^{\mathrm{n}}}\right\|_F}
= \frac{\mathcal{I}^{i}\left(\mathcal{D}^{\,\mathrm{n}}_{io}\right)}{\sqrt{\dim\mathcal{N}(\mathrm{A}^{\mathrm{n}})}}.
\label{eq:DII_int}
\end{equation}
for $\dim\mathcal{N}(\mathrm{A}^{\mathrm n})>0$; otherwise, $\bar{\mathcal{I}}^{i}(\mathcal{D}_{io}^{\mathrm n})=0$ by convention.
\end{proposition}

The normalization in \eqref{eq:DII_int} converts the accumulated projection residual into an average residual per free coefficient direction. Unlike the raw residual, $\bar{\mathcal I}^{i}$ is bounded in the interval $[0,1]$, which makes it more convenient for specifying a practical tolerance for approximate internal informativity. A smaller value indicates stronger internal informativity under the prescribed data configuration, with $\bar{\mathcal I}^{i}=0$ corresponding to exact internal uniqueness.

\begin{proposition}
\label{prop:DII_int_properties}
The normalized index $\bar{\mathcal{I}}^{i}(\mathcal{D}^{\,\mathrm{n}}_{io})$ satisfies the following properties:
\begin{enumerate}
\item[(i)] \emph{Range:} $0\le \bar{\mathcal{I}} ^{i}(\mathcal{D}^{\,\mathrm{n}}_{io}) \le 1$.
\item[(ii)] \emph{Consistency with the noise-free criterion:} if the dataset is noise-free and the induced representation is exactly internally informative (Theorem~\ref{thm:feasibility_decomposition}), then $\bar{\mathcal{I}}^{i}(\mathcal{D}_{io}^n) = 0$.
\item[(iii)] \emph{Basis independence:} the value of $\bar{\mathcal{I}}^{i}(\mathcal{D}^{\,\mathrm{n}}_{io})$ is invariant to the particular orthonormal bases used to represent $\mathcal{N}(\mathrm{A}^{\mathrm n})$ and $\mathcal{N}(\overline{\mathrm{A}}^{\mathrm n})$. 
\end{enumerate}
\end{proposition}

\begin{proof}
For notational simplicity, denote $\mathsf{P}:=\mathsf{P}_{\mathcal{N}(\overline{\mathrm{A}}^{\mathrm{n}})}$.

(i) Since $\mathsf{P}$ is an orthogonal projector, the residual operator $(I-\mathsf{P})$ is also an orthogonal projector and therefore satisfies: $\|I-\mathsf{P}\|_2 \leq 1$. Applying the submultiplicative property of the Frobenius norm yields:
\[
    \left\|
    (I-\mathsf{P})Q_{\mathrm{A}^{\mathrm{n}}}
    \right\|_F 
    \le \|I-\mathsf{P}\|_2 \|Q_{\mathrm{A}^{\mathrm{n}}}\|_F
    \le \|Q_{\mathrm{A}^{\mathrm{n}}}\|_F.
\]
which proves $0\le \bar{\mathcal{I}}^{i}(\mathcal{D}_{io}^{\mathrm n})\le 1$.

(ii) The result follows directly from Proposition~\ref{prop:projection_test_feasibility}.

(iii) Let $\widetilde{Q}_{\mathrm{A}^{\mathrm{n}}} = Q_{\mathrm{A}^{\mathrm{n}}}R$ be an alternative orthonormal basis of $\mathcal{N}(\mathrm{A}^{\mathrm{n}})$, where $R$ is an orthogonal matrix. By unitary invariance of the Frobenius norm:
\[
    \left\| (I-\mathsf{P}) \widetilde{Q}_{\mathrm{A}^{\mathrm{n}}}
    \right\|_F = \left\| (I-\mathsf{P}) Q_{\mathrm{A}^{\mathrm{n}}}R \right\|_F
    = \left\| (I-\mathsf{P}) Q_{\mathrm{A}^{\mathrm{n}}} \right\|_F,
\]
Moreover, any orthonormal basis of $\mathcal{N}(\overline{\mathrm A}^{\mathrm n})$ generates the same orthogonal projector $\mathsf{P}$. Hence $\bar{\mathcal{I}}^{i}(\mathcal{D}^{\mathrm n}_{io})$ depends only on the underlying subspaces, not on the chosen basis.
\end{proof}

\subsection{Geometric Interpretation via Principal Angles}
\label{subsec:principal_angles}
Proposition~\ref{prop:DII_int} provides a natural geometric interpretation for the normalized internal DII. The subspace $\mathcal{N}(\mathrm{A}^{\mathrm n})$ characterizes the unconstrained coefficient directions that leave the prescribed condition invariant, whereas $\mathcal{N}(\overline{\mathrm{A}}^{\mathrm n})$ characterizes directions that are silent with respect to the response component. Therefore, the internal DII essentially measures the geometric misalignment between these two subspaces, quantifying the extent to which feasible ambiguity directions fail to be response-silent.

Let $\theta_1,\dots,\theta_d$ be the principal angles between $\mathcal{N}(\mathrm{A}^{\mathrm n})$ and $\mathcal{N}(\overline{\mathrm{A}}^{\mathrm n})$ \cite{deutsch1995angle}, where $d:=\min\{\dim\mathcal{N}(\mathrm{A}^{\mathrm n}),\dim\mathcal{N}(\overline{\mathrm{A}}^{\mathrm n})\}$.

\begin{proposition}[Principal-Angle Characterization]
\label{prop:DII_principal_angles}
Let $Q_{\mathrm{A}^{\mathrm n}}$ and $Q_{\overline{\mathrm{A}}^{\mathrm n}}$ be orthonormal bases of $\mathcal{N}(\mathrm{A}^{\mathrm n})$ and $\mathcal{N}(\overline{\mathrm{A}}^{\mathrm n})$, respectively. Then, we have:
\begin{equation}
\begin{aligned}
    \left\Vert
    \left(I-\mathsf{P}_{\mathcal{N}(\overline{\mathrm{A}}^{\mathrm n})}\right)
    Q_{\mathrm{A}^{\mathrm n}}
    \right\Vert_F^2 
    & =
    \dim\mathcal{N}(\mathrm{A}^{\mathrm n})
    -
    \left\|
    Q_{\overline{\mathrm{A}}^{\mathrm n}}^{\top}Q_{\mathrm{A}^{\mathrm n}}
    \right\|_F^2 .
\end{aligned}
\label{eq:DII_angle}
\end{equation}
In particular, if $\dim\mathcal{N}(\mathrm{A}^{\mathrm n}) \le  \dim\mathcal{N}(\overline{\mathrm{A}}^{\mathrm n})$, \eqref{eq:DII_angle} reduces to the normalized average squared sine of the principal angles:
\begin{equation}
{\bar{\mathcal{I}}^{i^2} } \left(\mathcal{D}^{\,\mathrm{n}}_{io}\right)
= \frac{1}{\dim\mathcal{N}(\mathrm{A}^{\mathrm{n}})} \sum_{i=1}^{\dim\mathcal{N}(\mathrm{A}^{\mathrm{n}})} \sin^2(\theta_i).
\label{eq:DII_angle_simple}
\end{equation}
\end{proposition}
Therefore, when \(\dim\mathcal N(\mathrm A^{\mathrm n})\leq \dim\mathcal N(\overline{\mathrm A}^{\mathrm n})\), the normalized internal DII is exactly the average sine of the principal angles associated with the inclusion violation.

\begin{proof}
Let $\mathsf{P} = Q_{\overline{\mathrm{A}}^{\mathrm{n}}}Q_{\overline{\mathrm{A}}^{\mathrm{n}}}^{\top}$. Because $\mathsf{P}$ is an orthogonal projector, $(I-\mathsf{P})$ is also an orthogonal projector, satisfying:
\[(I-\mathsf{P})^{\top}(I-\mathsf{P}) = I-\mathsf{P}.
\]
Then, by using the property that $\|M\|_F^2 = \mathrm{tr}(M^{\top}M)$, we expand the squared raw residual as follows:
\begin{equation}
    \begin{aligned}
    \|(I-\mathsf{P})Q_{\mathrm{A}^{\mathrm{n}}}\|_F^2
    &= \mathrm{tr}\!\left(Q_{\mathrm{A}^{\mathrm{n}}}^{\top}(I-\mathsf{P})^{\top}(I-\mathsf{P})Q_{\mathrm{A}^{\mathrm{n}}}\right) \\
    &= \mathrm{tr}\!\left(Q_{\mathrm{A}^{\mathrm{n}}}^{\top}(I-\mathsf{P})Q_{\mathrm{A}^{\mathrm{n}}}\right) \\
    &= \mathrm{tr}\!\left(Q_{\mathrm{A}^{\mathrm{n}}}^{\top}Q_{\mathrm{A}^{\mathrm{n}}}\right) - \mathrm{tr}\!\left(Q_{\mathrm{A}^{\mathrm{n}}}^{\top}\mathsf{P}Q_{\mathrm{A}^{\mathrm{n}}}\right).
    \end{aligned}
    \label{eq:squared_residual}
\end{equation}
Since $Q_{\mathrm{A}^{\mathrm{n}}}$ has orthonormal columns, $Q_{\mathrm{A}^{\mathrm{n}}}^{\top}Q_{\mathrm{A}^{\mathrm{n}}} = I$, so the first term can be represented as:
\begin{equation}
    \mathrm{tr}(Q_{\mathrm{A}^{\mathrm{n}}}^{\top}Q_{\mathrm{A}^{\mathrm{n}}}) = \dim\mathcal{N}(\mathrm{A}^{\mathrm{n}}). 
    \label{eq:squared_residual_first_term}
\end{equation}
For the second term, substituting $\mathsf{P} = Q_{\overline{\mathrm{A}}^{\mathrm{n}}}Q_{\overline{\mathrm{A}}^{\mathrm{n}}}^{\top}$ and using the trace property (i.e., $\mathrm{tr}(MM^{\top}) = \|M\|_F^2$) yields:
\begin{equation}
    \begin{aligned}
    \mathrm{tr}\!\left(Q_{\mathrm{A}^{\mathrm{n}}}^{\top}Q_{\overline{\mathrm{A}}^{\mathrm{n}}}Q_{\overline{\mathrm{A}}^{\mathrm{n}}}^{\top}Q_{\mathrm{A}^{\mathrm{n}}}\right)
    &= \left\|Q_{\overline{\mathrm{A}}^{\mathrm{n}}}^{\top}Q_{\mathrm{A}^{\mathrm{n}}}\right\|_F^2,
\end{aligned}
\label{eq:squared_residual_second_term}
\end{equation}
which proves the first identity in \eqref{eq:DII_angle}.

To establish the principal-angle interpretation, recall that the singular values of the cross-product matrix $Q_{\overline{\mathrm{A}}^{\mathrm{n}}}^{\top}Q_{\mathrm{A}^{\mathrm{n}}}$ are exactly the cosines of the principal angles $\theta_1, \dots, \theta_d$ between the two subspaces. The squared Frobenius norm of $Q_{\overline{\mathrm{A}}^{\mathrm{n}}}^{\top}Q_{\mathrm{A}^{\mathrm{n}}}$ equals the sum of its squared singular values~\cite{bjorck1973numerical, dhillon2008constructing}:
\begin{equation}
    \left\|Q_{\overline{\mathrm{A}}^{\mathrm{n}}}^{\top}Q_{\mathrm{A}^{\mathrm{n}}}\right\|_F^2 = \sum_{i=1}^{d}\cos^2(\theta_i).
    \label{eq:squared_residual_second_term2}
\end{equation}
Substituting \eqref{eq:squared_residual_first_term}, \eqref{eq:squared_residual_second_term}, and \eqref{eq:squared_residual_second_term2}, into \eqref{eq:squared_residual}, we have:
\begin{align*}
    \|(I-\mathsf{P})Q_{\mathrm{A}^{\mathrm{n}}}\|_F^2 
    &= \dim\mathcal{N}(\mathrm{A}^{\mathrm{n}}) - \sum_{i=1}^{d}\cos^2(\theta_i) \\
    &= \big(\dim\mathcal{N}(\mathrm{A}^{\mathrm{n}}) - d\big) + \sum_{i=1}^{d}\sin^2(\theta_i).
\end{align*}
Finally, if $\dim\mathcal{N}(\mathrm{A}^{\mathrm{n}}) \le \dim\mathcal{N}(\overline{\mathrm{A}}^{\mathrm{n}})$ (naturally satisfied due to causality), the dimension difference term vanishes since $d = \dim\mathcal{N}(\mathrm{A}^{\mathrm{n}})$. Dividing the squared residual by $\left\|Q_{\mathrm{A}^{\mathrm{n}}}\right\|_F^2 = \dim\mathcal{N}(\mathrm{A}^{\mathrm{n}})$ directly yields \eqref{eq:DII_angle_simple}. This also proves property (i) in Proposition \ref{prop:DII_int_properties} due to $0\leq \frac{\sum_{i=1}^{d}\sin^2{(\theta_i})}{d} \leq 1$.
\end{proof}

Hence, Proposition \ref{prop:DII_principal_angles} explicitly demonstrates \eqref{eq:DII_angle_simple} is an average measure for geometric misalignment (i.e., principle angles), thereby establishing a direct connection between the proposed internal DII and classical subspace perturbation theory. In particular, the principal angles between perturbed subspaces can be explicitly bounded using results such as Wedin's theorem \cite{wedin1972perturbation}, enabling computable upper bounds on the informativity degradation. This connection will be exploited in the subsequent sections to quantify how noise and system spectral properties affect the reliability of the data-driven representation.

\subsection{Perturbation Bound of the Internal DII} 
\label{subsec:stability_bounds}
The normalized internal DII is computed directly from the noisy dataset. Here, we provide additional theoretical support by explicitly showing how perturbation levels and spectral gaps influence the degradation of internal informativity. 

\begin{proposition}[Perturbation Bound of $\bar{\mathcal{I}}^{i}(\mathcal{D}_{io}^{\mathrm{n}})$]
\label{prop:perturbation_bound}
Let $(\mathrm{A},\overline{\mathrm{A}})$ denote the noise-free data matrices satisfying $\mathcal{N}(\mathrm{A})\subseteq\mathcal{N}(\overline{\mathrm{A}})$. Consider their perturbed counterparts in \eqref{eq:data_matrices_noise}. Suppose the perturbations satisfy
\begin{equation}
\|W_{\mathrm A}\|_2\leq\delta_{\mathrm A},
\qquad
\|W_{\overline{\mathrm A}}\|_2\leq\delta_{\overline{\mathrm A}}.
\label{eq:perturbations}
\end{equation}
Assume the perturbations are sufficiently small, and that the truncated-SVD numerical nullspaces are chosen as in Remark~\ref{rem:numerical_nullspace}, such that the effective nullspace dimensions remain invariant:
\[
d=\dim\mathcal{N}(\mathrm{A}^{\mathrm n})=\dim\mathcal{N}(\mathrm{A}).
\]
Let $\sigma_{\min}^{+}(\cdot)$ denote the smallest strictly positive singular value. If $ \delta_{\mathrm A}<\sigma_{\min}^{+}(\mathrm A)$, and $\delta_{\overline{\mathrm A}}<\sigma_{\min}^{+}(\overline{\mathrm A})$,
then
\begin{equation}
\bar{\mathcal{I}}^{i}\!\left(\mathcal{D}^{\,\mathrm{n}}_{io}\right)
\leq
B_{\mathrm W}
:=
\sqrt{2}\,
\frac{\delta_{\mathrm A}}{\sigma_{\min}^{+}(\mathrm A)-\delta_{\mathrm A}}
+
\frac{\delta_{\overline{\mathrm A}}}{\sigma_{\min}^{+}(\overline{\mathrm A})-\delta_{\overline{\mathrm A}}}.
\label{eq:DII_bound}
\end{equation}
Moreover, define:
\begin{equation}
r_{\mathrm{act}} := \min\!\left\{d, \operatorname{rank}(\overline{\mathrm A}^{\mathrm n})
\right\}.
\label{eq:active_dimension}
\end{equation}
Then, the normalized internal DII satisfies the capped bound
\begin{equation}
\bar{\mathcal{I}}^{i}\!\left(\mathcal{D}^{\,\mathrm{n}}_{io}\right)
\leq
\min\!\left\{
B_{\mathrm W},
\sqrt{\frac{r_{\mathrm{act}}}{d}}
\right\}.
\label{eq:DII_capped_bound}
\end{equation}
\end{proposition}

\begin{proof}
Let $\mathsf{P}_1 = Q_{\mathrm{A}^{\mathrm{n}}}Q_{\mathrm{A}^{\mathrm{n}}}^{\top}$ and $\mathsf{P}_2 = \mathsf{P}_{\mathcal{N}(\overline{\mathrm{A}}^{\mathrm{n}})}$ denote the orthogonal projectors onto the noisy nullspaces, and let $\mathsf{P}_1^*$ and $\mathsf{P}_2^*$ denote the corresponding noise-free projectors.
Since $\mathcal{N}(\mathrm{A}) \subseteq \mathcal{N}(\overline{\mathrm{A}})$, we have: 
\[
(I-\mathsf{P}_2^*)\mathsf{P}_1^*=\mathbf 0.
\]
By subtracting this term, we have:
\begin{align*}
(I-\mathsf{P}_2)\mathsf{P}_1
&=(I-\mathsf{P}_2)(\mathsf{P}_1-\mathsf{P}_1^*)
+(\mathsf{P}_2^*-\mathsf{P}_2)\mathsf{P}_1^*.
\end{align*}
Since $Q_{\mathrm{A}^{\mathrm n}}$ is an orthonormal basis for the range of $\mathsf P_1$,
\begin{equation}
\left\|(I-\mathsf P_2)Q_{\mathrm A^{\mathrm n}}\right\|_F
=
\left\|(I-\mathsf P_2)\mathsf P_1\right\|_F.
\label{eq:I(D_io)_FNorm_expansion}
\end{equation}
Applying the triangle inequality together with the submultiplicative property, i.e., $\|XY\|_F \le \|X\|_2\|Y\|_F$, yields:
\begin{equation}
    \begin{aligned}
    \left\| (I-\mathsf{P}_2)\mathsf{P}_1 \right\|_F
    &\le  \|I-\mathsf{P}_2\|_2  \, \|\mathsf{P}_1-\mathsf{P}_1^*\|_F \\
    &\quad + \|\mathsf{P}_2-\mathsf{P}_2^*\|_2 \, \|\mathsf{P}_1^*\|_F.
    \end{aligned}
    \label{eq:upper_bound_equation_1}
\end{equation}
Since $\mathsf{P}_2$ is an orthogonal projector, we have: 
\begin{equation}
    \|I-\mathsf{P}_2\|_2 = 1,\quad \|\mathsf{P}_1^*\|_F = \sqrt{\mathrm{rank}(\mathsf{P}_1^*)} = \sqrt{d}.
    \label{eq:upper_bound_equation_2}
\end{equation}
Therefore, substituting \eqref{eq:upper_bound_equation_2} into \eqref{eq:upper_bound_equation_1}, yields:
\begin{equation}
\left\| (I-\mathsf{P}_2)\mathsf{P}_1 \right\|_F \le \|\mathsf{P}_1-\mathsf{P}_1^*\|_F + \sqrt{d}\, \|\mathsf{P}_2-\mathsf{P}_2^*\|_2.
\label{eq:projector_split_bound}
\end{equation}
Next, by standard singular-subspace perturbation bounds~\cite{li2006matrix,wedin1972perturbation}, we have: 
\begin{equation}
\|\mathsf P_2-\mathsf P_2^*\|_2
\leq
\frac{\delta_{\overline{\mathrm A}}}{\sigma_{\min}^{+}(\overline{\mathrm A})-\delta_{\overline{\mathrm A}}},
\label{eq:P2_bound}
\end{equation}
and
\begin{equation}
\|\mathsf P_1-\mathsf P_1^*\|_2
\leq
\frac{\delta_{\mathrm A}}{\sigma_{\min}^{+}(\mathrm A)-\delta_{\mathrm A}}.
\label{eq:P1_bound}
\end{equation}
Since $\operatorname{rank}(\mathsf P_1-\mathsf P_1^*)\leq2d$,
\begin{equation}
\|\mathsf P_1-\mathsf P_1^*\|_F
\leq
\sqrt{2d}\,\|\mathsf P_1-\mathsf P_1^*\|_2.
\label{eq:P1_bound_F}
\end{equation}
Substituting \eqref{eq:P2_bound}--\eqref{eq:P1_bound_F} into \eqref{eq:projector_split_bound} and dividing by $\|Q_{\mathrm A^{\mathrm n}}\|_F=\sqrt d$ proves \eqref{eq:DII_bound}.

For the geometric cap, note that $I-\mathsf P_2$ is the
orthogonal projector onto $\mathcal N(\overline{\mathrm A}^{\mathrm n})^{\perp}$.
Therefore,
\begin{equation}
\operatorname{rank}\!\left(
\left(I-\mathsf P_2\right)Q_{\mathrm A^{\mathrm n}}
\right)
\leq
\min\!\left\{
d,
\dim\mathcal N(\overline{\mathrm A}^{\mathrm n})^{\perp}
\right\}
=
r_{\mathrm{act}},
\label{eq:leakage_rank_cap}
\end{equation}
where
$\dim\mathcal N(\overline{\mathrm A}^{\mathrm n})^{\perp}
=
\operatorname{rank}(\overline{\mathrm A}^{\mathrm n})$
follows from the rank--nullity relation.
Hence, at most $r_{\mathrm{act}}$ independent directions in
$\mathcal N(\mathrm A^{\mathrm n})$ can have nonzero components
orthogonal to
$\mathcal N(\overline{\mathrm A}^{\mathrm n})$.

Moreover, $\left\| \left(I-\mathsf P_2\right)Q_{\mathrm A^{\mathrm n}} \right\|_2 \leq 1$, since $I-\mathsf P_2$ is a nonexpansive orthogonal projector
and $Q_{\mathrm A^{\mathrm n}}$ has orthonormal columns.
By $\|X\|_F \leq \sqrt{\operatorname{rank}(X)}\,\|X\|_2$, we therefore obtain
\begin{align*}
    \bar{\mathcal I}^{i}\!\left(\mathcal D_{io}^{\mathrm n}\right)
    &=
    \frac{1}{\sqrt d}
    \left\|
    \left(I-\mathsf P_2\right)Q_{\mathrm A^{\mathrm n}}
    \right\|_F \\
    &\leq
    \sqrt{\frac{r_{\mathrm{act}}}{d}}
    \left\|
    \left(I-\mathsf P_2\right)Q_{\mathrm A^{\mathrm n}}
    \right\|_2 \\
    &\leq
    \sqrt{\frac{r_{\mathrm{act}}}{d}}.
\end{align*}
Combining this geometric bound with
\eqref{eq:DII_bound}
proves \eqref{eq:DII_capped_bound}.
\end{proof}

\begin{remark}
\label{rem:perturbation_bound_interpretation}
Proposition~\ref{prop:perturbation_bound} shows that internal informativity degradation is governed by the perturbation levels $(\delta_{\mathrm A},\delta_{\overline{\mathrm A}})$ and the spectral margins $(\sigma_{\min}^{+}(\mathrm A),\sigma_{\min}^{+}(\overline{\mathrm A}))$. The geometric term $\sqrt{r_{\mathrm{act}}/d}$ further refines the intrinsic bound $\bar{\mathcal I}^{i}\leq 1$ by accounting for the maximum number of directions that can contribute nonzero inclusion violation. Hence, \eqref{eq:DII_capped_bound} remains informative even when the Wedin-type bound exceeds the admissible geometric range.
\end{remark}

\begin{definition}[Internal $\varepsilon$-Informativity]
\label{def:eps_feasibility}
Given $\varepsilon_{\mathrm{int}}\in(0,1)$, a noisy dataset $\mathcal{D}_{io}^{\mathrm n}$ is said to be \emph{internally $\varepsilon_{\mathrm{int}}$-informative} if:
\begin{equation}
\bar{\mathcal{I}}^{i}\!\left(\mathcal{D}_{io}^{\mathrm n}\right) \le \varepsilon_{\mathrm{int}}.
\label{eq:eps_feasible}
\end{equation}
The tolerance $\varepsilon_{\mathrm{int}}$ should be selected for a prescribed trajectory configuration, rather than interpreted as a universal threshold independent of horizon, data length, and system.
\end{definition}

\begin{example}
\label{ex:noise_level_internal_dii}
We evaluate the normalized internal DII under different measurement-noise levels and different lengths of the dataset. Specifically, we reuse the SISO LTI system in \eqref{eq:SISO_LTI_system}. For each selected data length $T$, a nominal noise-free trajectory $y^d_{[1,T]}$ is first generated from a fixed input sequence $u^d_{[0,T-1]}$ and the initial condition $x(0)=\mathbf 0$. 

To isolate the influence of measurement noise on internal informativity, we construct noisy datasets by corrupting the same clean output trajectory with additive Gaussian noise:
\begin{equation}
\tilde y = y^d+e^d, \qquad 
e^d\sim \mathcal N\left(0,\sigma_{j}^2\right),
\label{eq:output_noise_example}
\end{equation}
where $\sigma_j \in \{10^{-3}, 5\times10^{-3},\, 10^{-2},\, 5\times10^{-2},\, 10^{-1}\}$. For each fixed data length $T$, all datasets share the same input and nominal output trajectory. 

For each noisy dataset, we construct the data matrices $(\mathrm A^{\mathrm n},\overline{\mathrm A}^{\mathrm n})$ using $T_{\mathrm{ini}}=2$ and $T_f=3$. We then compute both the raw internal DII $\mathcal I^i$, normalized internal DII $\bar{\mathcal I}^i$, and the prediction error $(\epsilon = \overline{\mathrm{A}}^{\mathrm{n}}g - y)$. 

The results are shown in Fig.~\ref{fig:raw_normalized_internal_dii_noise}. 
For each fixed data length, both the raw and normalized internal DII increase as the output-noise level becomes larger, confirming that measurement noise degrades the nullspace-inclusion geometry associated with response uniqueness. 
However, the raw internal DII does not clearly reflect the benefit of increasing the data length. Although a larger $T$ provides more Hankel columns and leads to a smaller prediction error, the raw DII curves remain close to each other across different values of $T$. 

\begin{figure}[!htpb] 
    \centering 
    \includegraphics[width=0.95\linewidth]{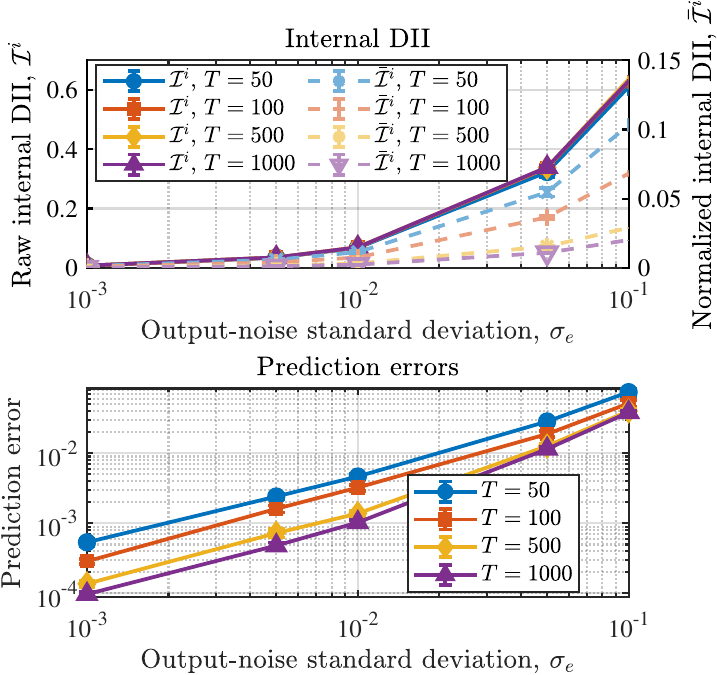} 
    \caption{Raw internal DII $\mathcal{I}^i$ (left y-axis) and normalized internal DII $\bar{\mathcal{I}}^i$ (right y-axis) in the upper figure, and prediction error in the lower figure, under different output-noise levels and data lengths (i.e., $T=\{50,100,500,1000\}$).} 
    \label{fig:raw_normalized_internal_dii_noise} 
\end{figure}
By contrast, the normalized internal DII removes this direct dimensional scaling. 
As a result, $\bar{\mathcal I}^i$ provides a more comparable measure across different data lengths (i.e., ranging from $[0,1]$) and better reflects the improvement brought by additional data. 
Particularly, larger datasets generally yield lower normalized DII values, consistent with the reduced prediction error. 
\end{example}

Definition~\ref{def:eps_feasibility} and Example~\ref{ex:noise_level_internal_dii} show that the proposed normalized internal DII provides a practical relaxation of exact internal informativity for noisy data. It quantifies whether the noisy data-induced representation approximately preserves response uniqueness within a user-specified tolerance, while the example confirms its sensitivity to increasing measurement noise and its improved comparability over the raw residual. In this sense, Problem~\ref{prob:2} is addressed by a computable, data-dependent, bounded, and normalized index for evaluating approximate internal data informativity.

\begin{remark}[Implications for modeling and control]
Beyond its role in quantifying internal informativity, under external completeness, the internal DII may serve as a data-dependent indicator of the achievable prediction accuracy and control performance in SysID with MPC, subspace predictive control, and DeePC. In this sense, the internal DII plays a role analogous to the FIM in input--state identification: while the latter quantifies the information available for parameter estimation, the former assesses trajectory-level information relevant to prediction invariance.
\end{remark}

\section{Main Results III: External Data Informativity}
\label{sec:main3_external}
Main Results II characterize the \emph{internal} component of data informativity. However, the internal informativity alone does not guarantee that the collected data are rich enough to represent all admissible trajectories of the true system. 

This section addresses Problem~\ref{prob:3} by developing the \emph{external} component of data informativity. While classical rank or PE-type conditions provide binary certificates of behavioral coverage in the noise-free setting, such tests are numerically fragile in the presence of noise and do not quantify how well the data cover unseen trajectories. Therefore, we introduce a data-dependent external DII to quantify whether the collected trajectories sufficiently and robustly cover the admissible trajectory space required for direct data-driven representation. 

\subsection{Spectral Conditioning and Prediction Robustness}
The internal informativity ensures that, once a trajectory condition is feasible, the data-induced representation gives a unique response. However, external informativity also requires the collected data to represent unseen or perturbed system trajectories in a numerically robust way. However, practical prediction also depends on how sensitively the coefficient vector changes when the prescribed condition is perturbed (i.e., $\tilde{w}_{\mathrm{c}}$). This sensitivity is governed by the spectral conditioning of the data-induced matrix $\mathrm A$.

Consider the noise-free data-induced equation in
\eqref{eq:AAg_bbbar} satisfying the nullspace inclusion condition \eqref{eq:nullspace_inclusion}. Let $ w_{\mathrm c}\in \operatorname{Im}(\mathrm A)$, and let:
\begin{equation}
    \tilde w_{\mathrm c} = w_{\mathrm c} + \Delta w_{\mathrm c}.
    \label{eq:perturbated_Ax=b}
\end{equation}
Here, $\tilde w_{\mathrm c}$ can represent both clean or perturbed prescribed conditions, which actually reflect whether $\mathrm{A}$ is rank-deficient or not. In other words, $\Delta w_{\mathrm{c}}$ is used to represent measurement noise or a trajectory that cannot be represented by $\mathrm{A}$ established by the collected dataset. Without loss of generality, let $\tilde g$ be any least-squares solution satisfying:
\[
    \tilde g  \in  \arg\min_g  \|\mathrm A g-\tilde w_{\mathrm c}\|_2 .
\]

\begin{proposition}[Prediction robustness]
\label{prop:effect_ill_condition}
Let $ g_{\min}^{\ast} := \mathrm A^\dagger w_{\mathrm c}$
be the minimum-norm nominal solution, and define the nominal and perturbed responses as $ w_{\mathrm r}:=\overline{\mathrm A}g_{\min}^{\ast}$ and $
    \tilde w_{\mathrm r}:=\overline{\mathrm A}\tilde g$, respectively. Then the induced response perturbation can be given as follows:
\[
    \epsilon_{w_{\mathrm r}}
    :=
    \tilde w_{\mathrm r}-w_{\mathrm r}
\]
which satisfies the following upper bound:
\begin{equation}
    \|\epsilon_{w_{\mathrm r}}\|_2
    \le
    \|\overline{\mathrm A}\|_2\,
    \kappa(\mathrm A)\,
    \|g_{\min}^{\ast}\|_2\,
    \frac{\|\Delta w_{\mathrm c}\|_2}{\|w_{\mathrm c}\|_2},
    \label{eq:error_upper_bound}
\end{equation}
for $w_{\mathrm c}\neq 0$, where $\kappa(\mathrm A) = \|\mathrm A\|_2\|\mathrm A^\dagger\|_2 = \frac{\sigma_1(\mathrm A)}
    {\sigma_{\min}^{+}(\mathrm A)} $
is the generalized condition number of $\mathrm A$, and
$\sigma_{\min}^{+}(\mathrm A)$ denotes the smallest strictly positive singular
value of $\mathrm A$.
\end{proposition}

\begin{proof}
Since $w_{\mathrm c}\in\operatorname{Im}(\mathrm A)$, the minimum-norm nominal solution is:
\begin{equation}
    \label{eq:g_solution1}
    g_{\min}^{\ast} = \mathrm A^\dagger w_{\mathrm c},
\end{equation}
and it satisfies $ \mathrm A g_{\min}^{\ast}=w_{\mathrm c}$. For $\tilde w_{\mathrm c}$, which does not belong to $\operatorname{Im}(\mathrm A)$ (due to noise or insufficient completeness), the least-squares solutions of $ \min_g \|\mathrm A g-\tilde w_{\mathrm c}\|_2 $ are given by:
\begin{equation}
    \label{eq:g_solution2}
    \tilde g = \mathrm A^\dagger \tilde w_{\mathrm c} + v, \qquad  v \in \mathcal N(\mathrm A).
\end{equation}
Therefore, the coefficient vector change is:
\begin{equation}
    \begin{aligned}
    \tilde g-g_{\min}^{\ast} & = \mathrm A^\dagger(\tilde w_{\mathrm c}-w_{\mathrm c}) + v \\
    &= \mathrm A^\dagger\Delta w_{\mathrm c} + v, \qquad v\in\mathcal N(\mathrm A).
    \label{eq:g_changes}
\end{aligned}
\end{equation}
Referring to \eqref{eq:AAg_bbbar}, the induced response perturbation is:
\begin{equation}
    \label{eq:epison_1}
    \epsilon_{w_{\mathrm r}}
    = \tilde w_{\mathrm r}-w_{\mathrm r} = \overline{\mathrm A}(\tilde g-g_{\min}^{\ast}).
\end{equation}
Substituting \eqref{eq:g_solution1}, \eqref{eq:g_solution2}, and \eqref{eq:g_changes} into \eqref{eq:epison_1} gives:
\[
    \epsilon_{w_{\mathrm r}}
    =
    \overline{\mathrm A}\mathrm A^\dagger\Delta w_{\mathrm c}
    +
    \overline{\mathrm A}v.
\]
Under the internal informativity condition \eqref{eq:nullspace_inclusion}, we have prediction invariance  for all $v\in\mathcal N(\mathrm A)$, i.e., $\overline{\mathrm A}v=0$. Hence, \eqref{eq:epison_1} becomes:
\[
    \epsilon_{w_{\mathrm r}}
    =
    \overline{\mathrm A}\mathrm A^\dagger\Delta w_{\mathrm c}.
\]
Taking the Euclidean norm, we obtain this inequality equation: $ \|\epsilon_{w_{\mathrm r}}\|_2  \le  \|\overline{\mathrm A}\|_2 \|\mathrm A^\dagger\|_2 \|\Delta w_{\mathrm c}\|_2$. By using $ \|\mathrm A^\dagger\|_2 = \frac{\kappa(\mathrm A)}{\|\mathrm A\|_2}$, we obtain:
\begin{equation}
    \label{eq:epsilon_2}
    \|\epsilon_{w_{\mathrm r}}\|_2
    \le
    \|\overline{\mathrm A}\|_2
    \frac{\kappa(\mathrm A)}{\|\mathrm A\|_2}
    \|\Delta w_{\mathrm c}\|_2.
\end{equation}
Moreover, since $w_{\mathrm c} = \mathrm A g_{\min}^{\ast}$,
we have $\|w_{\mathrm c}\|_2 = \|\mathrm A g_{\min}^{\ast}\|_2 \leq \|\mathrm A\|_2 \|g_{\min}^{\ast}\|_2$. For $w_{\mathrm c}\neq 0$, this implies:
\begin{equation}
    \label{eq:epsilon_3}
    \frac{1}{\|\mathrm A\|_2}
    \le
    \frac{\|g_{\min}^{\ast}\|_2}{\|w_{\mathrm c}\|_2}.
\end{equation}
Substituting \eqref{eq:epsilon_3} into \eqref{eq:epsilon_2} yields \eqref{eq:error_upper_bound}. This completes the proof.
\end{proof}


\begin{remark}
\label{rem:ls_feasibility_perturbed_condition}
Proposition \ref{prop:effect_ill_condition} reveals a critical bottleneck: only the perturbation component outside $\operatorname{Im}(\mathrm A)$ contributes to the residual. 
Whenever $\tilde w_{\mathrm c} \notin \operatorname{Im}(\mathrm A)$, the collected data lacks the capability to perfectly reconstruct the prescribed condition, leading to an unavoidable feasibility gap. 

When this gap is small, the least-squares trajectory remains close to $\tilde w_{\mathrm c}$, while the resulting response perturbation is actually governed by the amplification operator $\kappa(\mathrm{A})$.

\end{remark}

\subsection{From Spectral Conditioning to Behavioral Completeness}
Proposition~\ref{prop:effect_ill_condition} and Remark~\ref{rem:ls_feasibility_perturbed_condition} show that the spectral conditioning of $\mathrm A$ affects prediction robustness via least-squares feasibility. We now connect this numerical property to behavioral completeness.

For a trajectory partition $w=\operatorname{col}(w_{\mathrm c},w_{\mathrm r})$,  behavioral completeness means that every admissible system trajectory can be represented by the collected data:
\[
 w \in \mathscr{B}_{L}(\mathcal{D}_{io}), \quad \forall w \in \mathscr{B}_{L}(\mathcal{S})
\]
Sufficiently, the partitioned prescribed condition $w_{\mathrm c}$ and response component $w_{\mathrm r}$ should be representable through $(\mathrm A,\overline{\mathrm A})$ via the same coefficient vector $g$, i.e.,
\begin{equation}
    \left\{
        \begin{aligned}
            & w_\mathrm{c} \in \mathrm{Im}(\mathrm{A}) \\
            & w_\mathrm{r} \in \mathrm{Im}(\overline{\mathrm{A}})
        \end{aligned}
    \right. \quad \forall \operatorname{col}(w_{\mathrm c},w_{\mathrm r}) \in \mathscr{B}_{L}(\mathcal{S})
    \label{eq:behavioral_completeness_1}
\end{equation}
For representation convenience, let $\mathscr A$ and $\mathscr{\overline{A}}$ denote ideal basis matrices of all admissible $w_{\mathrm{c}}$ and $w_{\mathrm{r}}$ trajectories, respectively. Then, condition \eqref{eq:behavioral_completeness_1} becomes:
\begin{equation}
    \label{eq:behavioral_completeness_2}
    \mathrm{Im}(\mathrm{A}) = \mathrm{Im}(\mathscr A),\qquad \mathrm{Im}(\mathrm{\overline{A}}) = \mathrm{Im}(\mathscr{\overline{A}})
\end{equation}

Furthermore, for LTI systems, once the internal uniqueness condition in \eqref{eq:nullspace_inclusion} holds, $w_\mathrm{r}$ is uniquely determined whenever the prescribed condition $w_\mathrm{c}$ is feasible. Therefore, under  \eqref{eq:nullspace_inclusion}, external completeness can be characterized by whether $\mathrm A$ spans all admissible prescribed conditions. Then, \eqref{eq:behavioral_completeness_2} can be further simplified as:
\begin{equation}
    \mathscr{B}_{L}(\mathcal{D}_{io}) \equiv \mathscr{B}_{L}(\mathcal{S}) \Leftrightarrow  
    \{\mathrm{Im}(\mathrm{A}) = \mathrm{Im}(\mathscr A) \mid \text{satisfy \eqref{eq:nullspace_inclusion}}\}
    \label{eq:behavioral_completeness_3}
\end{equation}

Furthermore, we connect the above relations to the matrix rank analysis indicated by the classical PE condition. From behavioral system theory, we have the following remark.

\begin{remark}[Behavioral Completeness and Rank Condition]
\label{rem:completeness_bottleneck}
Consider an LTI system $\mathcal{S}$ with its minimal representation. Then the admissible trajectory subspace represented by $\mathscr A$ has intrinsic dimension \cite{coulson2019data}:
\begin{equation}
    \label{eq:equivalence_rank_A}
    \mathrm{rank}(\mathscr A) = \underbrace{mL+n(\mathcal{S})}_{\rho}.
\end{equation}
\end{remark}

Mathematically, the rank condition in Remark \ref{rem:completeness_bottleneck} helps to connect spectral conditioning to behavioral completeness. As shown in Remark~\ref{rem:ls_feasibility_perturbed_condition}, local infeasibility ($\tilde w_{\mathrm c} \notin \operatorname{Im}(\mathrm A)$) introduces unavoidable representation errors. Thus, external completeness demands global feasibility, requiring $\operatorname{Im}(\mathrm A)$ to cover all admissible trajectories of $\mathcal{S}$.
Hence, \eqref{eq:behavioral_completeness_3} can be simplified due to the absence of the ideal basis matrix $\mathscr{A}$:
\begin{equation}
    \mathscr{B}_{L}(\mathcal{D}_{io}) \equiv \mathscr{B}_{L}(\mathcal{S}) \Leftrightarrow  
    \{\mathrm{rank}(\mathrm{A}) = \rho \mid \text{satisfy \eqref{eq:nullspace_inclusion}}\}
    \label{eq:behavioral_completeness_4}
\end{equation}
Fundamentally, this rank equivalence inherently requires the collected input data to be persistently exciting.

\subsection{External Data Informativity Index for Behavioral Completeness}
Remark \ref{rem:completeness_bottleneck} shows that external completeness is equivalent to attaining the target trajectory-space dimension. However, this rank condition in \eqref{eq:behavioral_completeness_4} is only a binary exact-arithmetic certificate and is insufficient for practical dataset evaluation. Measurement noise may lift zero singular values and make a rank-deficient data matrix appear full rank, while weak excitation may satisfy the required rank condition but leave some admissible trajectory directions poorly represented.

The spectral conditioning analysis in Proposition~\ref{prop:effect_ill_condition} suggests that external informativity should be assessed not only by whether the target rank is reached, but also by how robustly it is reached. Thus, we establish the external DII as follows.

\begin{proposition}[External data informativity index]
\label{prop:DII_ext}
Let $\rho$ denote the target dimension of the admissible prescribed-condition space. For the noisy trajectory matrix $\mathrm A^{\mathrm n}$ constructed from an offline dataset $\mathcal D_{io}^{\mathrm n}$, define external DII as:
\begin{equation}
    \mathcal I^{e}(\mathcal D_{io}^{\mathrm n})
    :=
    \frac{1}{\kappa_{\rho}(\mathrm A^{\mathrm n})}
    =
    \frac{\sigma_{\rho}(\mathrm A^{\mathrm n})}
         {\sigma_1(\mathrm A^{\mathrm n})},
    \label{eq:external_DII}
\end{equation}
where $\sigma_1(\mathrm A^{\mathrm n})$ and $\sigma_{\rho}(\mathrm A^{\mathrm n})$ denote the largest and the $\rho$-th singular values of $\mathrm A^{\mathrm n}$, respectively. 

Then, $\mathcal I^{e}(\mathcal D_{io}^{\mathrm n})\in[0,1]$ provides a normalized spectral measure of external data informativity. Larger values indicate that the target prescribed-condition directions are more uniformly represented and numerically robust. In particular:
\begin{itemize}
\item If $\operatorname{rank}(\mathrm A^{\mathrm n})<\rho$, then $\sigma_{\rho}(\mathrm A^{\mathrm n})=0$ and $\mathcal I^{e}(\mathcal D_{io}^{\mathrm n})=0$, indicating insufficient external data informativity.

\item If $\operatorname{rank}(\mathrm A^{\mathrm n}) \geq \rho$, then $\sigma_{\rho}(\mathrm A^{\mathrm n}) \geq \sigma_{\min}^{+}(\mathrm A^{\mathrm n}) \geq 0$, indicating possibly sufficient external data informativity. In this case, rank condition alone is no longer informative, while $\mathcal I^{e}(\mathcal D_{io}^{\mathrm n}) $ evaluates the relative strength of the $\rho$-th dominant direction compared with the strongest direction.
\end{itemize}
\end{proposition}

\begin{proof}
For a nonzero data matrix $\mathrm{A^n}$, the singular values satisfy $\sigma_1(\mathrm A^{\mathrm n})
    \ge \sigma_2(\mathrm A^{\mathrm n}) \ge \cdots \ge 0$. Therefore, we have:
\[
    0 \le \frac{\sigma_{\rho}(\mathrm A^{\mathrm n})}{\sigma_1(\mathrm A^{\mathrm n})} \le 1, \qquad \text{if } \sigma_1(\mathrm A^{\mathrm n})>0.
\]
Thus, $\mathcal I^{e}(\mathcal D_{io}^{\mathrm n})$ is normalized to the interval $[0,1]$.

If $\operatorname{rank}(\mathrm A^{\mathrm n})<\rho$, then the $\rho$-th singular value is zero, and therefore $\mathcal I^{e}(\mathcal D_{io}^{\mathrm n})=0$. If $\operatorname{rank}(\mathrm A^{\mathrm n})=\rho$, then the first $\rho$ singular values are strictly positive (from collected data or noise), so $\sigma_{\rho}(\mathrm A^{\mathrm n})=\sigma_{\min}^{+}(\mathrm A^{\mathrm n})$. Consequently,
\[
\mathcal I^{e}(\mathcal D_{io}^{\mathrm n}) = \frac{\sigma_{\min}^{+}(\mathrm A^{\mathrm n})}{\sigma_1(\mathrm A^{\mathrm n})} = \frac{1}{\kappa_{\rho}(\mathrm A^{\mathrm n})}.
\]
If $\operatorname{rank}(\mathrm A^{\mathrm n})>\rho$, $\mathcal I^{e}(\mathcal D_{io}^{\mathrm n})$ remains well-defined and measures the relative strength of the $\rho$-th singular direction. Thus, the proposed index extends the binary rank condition into a normalized spectral measure of target-dimensional coverage.
\end{proof}

The external DII can be viewed as a relaxation of the binary rank-based behavioral completeness condition. A rank deficiency ($\operatorname{rank}(\mathrm A) < \rho$) strictly yields $\mathcal I^e=0$. Conversely, if the target dimension is algebraically reached but the $\rho$-th singular value is significantly smaller than the dominant one, the collected trajectories only weakly excite certain admissible directions, leading to poor predictive robustness. Thus, $\mathcal I^e$ quantifies not only whether the target space is spanned, but also how robustly it is represented.

In practice, measurement noise often artificially inflates the empirical rank such that $\operatorname{rank}(\mathrm A^{\mathrm n}) \ge \rho$, creating a false illusion of behavioral completeness. To rigorously address this noise-induced ambiguity, we explicitly analyze its impact on the spectral conditioning via the following perturbation bound.
\begin{remark}[Perturbation Bound of $\mathcal{I}^{e}(\mathcal{D}_{io}^{\mathrm{n}})$] 
\label{rem:external_DII_noise}
Suppose $\mathrm A^{\mathrm n}=\mathrm A+W_{\mathrm A}$ and the noiseless data are incomplete relative to the target dimension $\rho$, we have $ \operatorname{rank}(\mathrm A)< \rho \leq \operatorname{rank}(\mathrm{A^n})$. By the singular-value perturbation bound, we have:
\begin{equation} 
    |\sigma_i(\mathrm A^{\mathrm n})-\sigma_i(\mathrm A)| \le \|W_{\mathrm A}\|_2.
    \label{eq:singular_value_perturbation} 
\end{equation}
Since $\sigma_\rho(\mathrm A)=0$, we obtain:
\begin{equation} 
    \sigma_\rho(\mathrm A^{\mathrm n}) \le \|W_{\mathrm A}\|_2. 
    \label{eq:sigma_rho_noise_bound} 
\end{equation} 
Moreover, if $\|W_{\mathrm A}\|_2<\sigma_1(\mathrm A)$, then we have the upper bound of the external DII:
\begin{equation} 
\mathcal I^e(\mathcal D_{io}^{\mathrm n}) = \frac{\sigma_\rho(\mathrm A^{\mathrm n})} {\sigma_1(\mathrm A^{\mathrm n})} \le \frac{\|W_{\mathrm A}\|_2} {\sigma_1(\mathrm A)-\|W_{\mathrm A}\|_2}. 
\label{eq:external_DII_noise_bound} 
\end{equation} 
\end{remark}

Remark~\ref{rem:external_DII_noise} explicitly shows small perturbations may lift zero singular values to nonzero values, but the lifted singular values remain at the perturbation level. Consequently, compared to existing quantitative PE methods that rely solely on checking the absolute magnitude of $\sigma_\rho(\mathrm A^{\mathrm n})$ \cite{coulson2022quantitative}, the normalized ratio formulated in Proposition~\ref{prop:DII_ext} offers a more reliable and practical metric for evaluating external completeness in noisy environments.

Another practical issue in applying the external DII is the selection of the target dimension $\rho$. 
Although $\mathcal I^e$ is computed from the data matrix $\mathrm A^{\mathrm n}$, the index $\rho=mL+n(\mathcal S)$ depends on the system order, which is generally unavailable for unknown systems when only input-output data are given. Therefore, directly using \eqref{eq:external_DII} may not be purely data-dependent unless the target dimension can be inferred from data.

The internal DII provides a practical way to alleviate this difficulty. 
Since internal uniqueness is expected to hold once $T_{\mathrm{ini}}\geq \ell(\mathcal S)$, one can gradually increase $T_{\mathrm{ini}}$ and compute $\bar{\mathcal I}^{i}(\mathcal D_{io}^{\mathrm n};T_{\mathrm{ini}})$.
The system lag can be empirically estimated as the first value of $T_{\mathrm{ini}}$ at which the internal DII drops sharply from the previous value, approaches the noise floor, and remains nearly unchanged under further increases of $T_{\mathrm{ini}}$. 
Denote this estimate by $\hat{\ell}$.
\begin{proposition}[Data-Dependent Bounds for External DII]
\label{prop:DII_bounds}
Consider an observable LTI system with $p$ outputs. Assuming the system lag is reliably estimated such that $\hat{\ell} = \ell(\mathcal S)$, the target dimension $\rho$ is bounded by:
\begin{equation}
    mL+\hat{\ell} \le \rho \le mL+p\hat{\ell}.
    \label{eq:rho_interval}
\end{equation}
Consequently, by the non-increasing property of singular values, the true external DII $\mathcal I^{e}_{\rho}$ is strictly bracketed by two computable, purely data-dependent ratios:\begin{equation}
    \mathcal I^{e}_{\mathrm{low}}
    \le
    \mathcal I^{e}_{\rho}
    \le
    \mathcal I^{e}_{\mathrm{upp}},
    \label{eq:external_DII_bracket}
\end{equation}
where the upper and lower bounds are defined as:
\begin{equation}
    \mathcal I^{e}_{\mathrm{upp}}
    :=
    \frac{\sigma_{mL+\hat{\ell}}(\mathrm A^{\mathrm n})}
         {\sigma_1(\mathrm A^{\mathrm n})},
    \qquad
    \mathcal I^{e}_{\mathrm{low}}
    :=
    \frac{\sigma_{mL+p\hat{\ell}}(\mathrm A^{\mathrm n})}
         {\sigma_1(\mathrm A^{\mathrm n})}.
    \label{eq:external_DII_bounds}
\end{equation}
\end{proposition}
    
\begin{remark}[Practical Evaluation of External Completeness]
\label{rem:DII_practical_usage}
Proposition~\ref{prop:DII_bounds} bypasses the need for the exact system order by evaluating two boundary conditions. The lower bound $\mathcal I^{e}_{\mathrm{low}}$ serves as a conservative assessment: if $\mathcal I^{e}_{\mathrm{low}}$ is sufficiently large, external completeness is robustly guaranteed for any admissible $\rho$. Conversely, the upper bound $\mathcal I^{e}_{\mathrm{upp}}$ acts as a necessary check: a small $\mathcal I^{e}_{\mathrm{upp}}$ directly implies a small true external DII, indicating poor data informativity. If the two bounds yield conflicting assessments (i.e., a large numerical gap), the dataset requires further examination, such as collecting more trajectories or incorporating prior system knowledge.
\end{remark}

In this sense, the internal DII not only evaluates response uniqueness, but also makes the external DII more practical and reliable as a data-dependent criterion.

\subsection{Comprehensive Data Informativity Criterion}
\label{subsec:comprehensive_DII}
While Propositions~\ref{prop:DII_ext} and \ref{prop:DII_bounds} provide a practical characterization of external completeness, it inherits a fundamental vulnerability common to quantitative PE methods. Under significant measurement noise, these metrics can become misleading: noise artificially inflates weak or zero singular values, creating the illusion that a poorly excited, corrupted dataset is persistently exciting.

To systematically resolve this limitation, we propose combining the external and internal DIIs into a comprehensive data informativity criterion:
\begin{equation}
    \mathfrak I(\mathcal D_{io}^{\mathrm n})
    :=
    \left(\bar{\mathcal I}^{i}(\mathcal D_{io}^{\mathrm n}),
    \mathcal I^{e}(\mathcal D_{io}^{\mathrm n}) \right).
    \label{eq:comprehensive_DII_pair}
\end{equation}

Accordingly, a noisy dataset is deemed sufficiently informative for trajectory-based direct system characterization if it simultaneously satisfies:
\begin{equation}
    \bar{\mathcal I}^{i}(\mathcal D_{io}^{\mathrm n})
    \le
    \varepsilon_{\mathrm{int}},
    \qquad
    \mathcal I^{e}(\mathcal D_{io}^{\mathrm n})
    \ge
    \varepsilon_{\mathrm{ext}},
    \label{eq:internal_external_thresholds}
\end{equation}
where $\varepsilon_{\mathrm{int}} \in [0,1]$ denotes the maximum tolerable violation of internal uniqueness, and $\varepsilon_{\mathrm{ext}} \in [0,1]$ represents the required threshold for external spectral robustness.

These two conditions must be evaluated hierarchically. Internal uniqueness serves as a rigorous prerequisite: assessing external completeness is meaningful only if the trajectory data can reliably preserve the uniqueness of the induced response. This hierarchy is motivated by a critical tension between the two indices under noise, as detailed below.

\begin{remark}[Noise-Induced Metric Conflict]
\label{rem:noise_conflict_internal_external}
Perturbation analyses reveal that measurement noise drives the internal and external DIIs in opposite directions. As indicated by \eqref{eq:external_DII_noise_bound}, noise can artificially lift the small singular values of $\mathrm A$, spuriously inflating $\mathcal I^{e}(\mathcal D_{io}^{\mathrm n})$ and falsely suggesting enhanced excitation. Conversely, Proposition~\ref{prop:perturbation_bound} demonstrates that this same noise exacerbates the violation of the null-space inclusion geometry, increasing $\bar{\mathcal I}^{i}(\mathcal D_{io}^{\mathrm n})$ and thus deteriorating internal response uniqueness. This inherent conflict forms the foundational premise for the joint criterion \eqref{eq:comprehensive_DII_pair}.
\end{remark}

By leveraging the conflict highlighted in Remark~\ref{rem:noise_conflict_internal_external}, the proposed criterion reliably guards against two catastrophic failure modes: (1) a dataset preserving internal uniqueness but lacking sufficient external excitation (failing the $\varepsilon_{\mathrm{ext}}$ threshold), and (2) a dataset appearing externally rich solely due to noise inflation, while severely violating response uniqueness (failing the $\varepsilon_{\mathrm{int}}$ threshold).

\begin{remark}[Empirical Threshold Guidelines]
\label{rem:DII_thresholds}
Although both indices are normalized within $[0,1]$, they behave differently in practice:
\begin{itemize}
    \item For the internal DII, the theoretical ideal is $\bar{\mathcal I}^{i}=0$. Empirically, a value as small as $0.05$ may indicate a detrimental loss of response uniqueness. For the internal DII, the theoretical ideal is
    $\bar{\mathcal I}^{i}=0$. Even a value around $0.05$ may indicate
    a detrimental loss of response uniqueness. As illustrated in
    Fig.~\ref{fig:DII_prediction_error}, the corresponding prediction
    error varies across systems and data lengths.
    \begin{figure}[!htpb]
    \centering
    \includegraphics[width=0.95\linewidth]{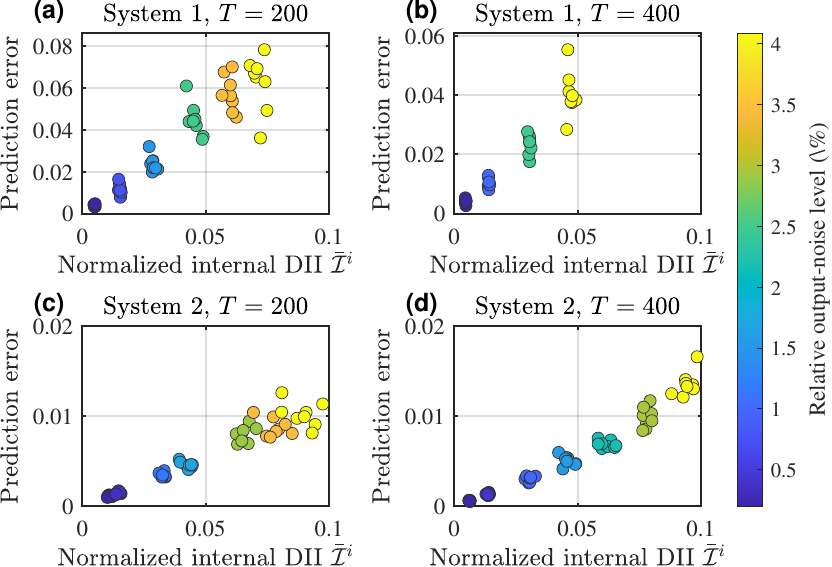}
    \caption{Prediction error versus normalized internal DII for two
    systems and two data lengths. The same DII range may correspond
    to different prediction-error levels, indicating that the internal
    threshold is configuration-dependent.}
    \label{fig:DII_prediction_error}
\end{figure}
    
    \item For the external DII, larger values are preferred, though they rarely approach 1. In standard numerical conditioning, $\mathcal I^e \lesssim 10^{-8}$ typically indicates severe rank deficiency or ill-conditioning \cite{golub2013matrix,higham2002accuracy}.
\end{itemize}
Ultimately, $\varepsilon_{\mathrm{int}}$ and $\varepsilon_{\mathrm{ext}}$ are problem-dependent and should be calibrated against the ambient noise level, data scaling, and specific robustness requirements.
\end{remark}

\begin{example}
\label{ex:internal_external_dii_noise}
We further evaluate the internal and external DII under structurally uninformative and informative-but-noisy datasets. The same SISO LTI system in \eqref{eq:SISO_LTI_system} is used. We set $T_{\mathrm{ini}}=2$, $T_f=3$, and hence $L=5$. The target dimension for the external DII is $\rho=mL+n=7$.

Two datasets are generated from $x(0)=0$: Dataset A uses a random input sequence (strongly exciting), while Dataset B uses a simple sinusoidal input (weakly exciting). For each dataset, additive Gaussian noise is then added to both the input and output data:
\begin{equation}
    u^{\mathrm n}=u^d+e_u,\qquad
    y^{\mathrm n}=y^d+e_y,
\end{equation}
where $e_u\sim\mathcal N(0,\sigma^2), e_y\sim\mathcal N(0,\sigma^2)$.
The noise standard deviation is selected as $\sigma \in  \{0,10^{-8},5\times10^{-8},10^{-7},\ldots,10^{-1}\}$. For each noise level, Monte Carlo simulations are conducted.

For each noisy dataset, we construct the data-induced matrices \eqref{eq:A_Abar_noisy} and compute both $\bar{\mathcal I}^{i}(\mathcal{D}_{io}^{\mathrm{n}})$ and $\mathcal I^e(\mathcal{D}_{io}^{\mathrm{n}})$. Since the system is SISO and $\hat \ell=2$, the lower and upper estimates for the external DII coincide with $\mathcal I^e$.

The results are shown in Fig.~\ref{fig:internal_external_dii_noise}. For Dataset A, $\mathcal I^e(\mathcal{D}_{io}^{\mathrm n})$ clearly stays above the reference threshold ($10^{-8}$) in the low-noise regime, while $\bar{\mathcal I}^{i}(\mathcal{D}_{io}^{\mathrm n})$ remains close to zero. This is consistent with richer trajectory coverage induced by the random input. Nevertheless, as the noise level becomes moderate, the separation between the strongly and weakly excited datasets becomes less conclusive, since noise may inflate the small singular values of $\mathrm A^{\mathrm n}$. Under severe noise, the increase of $\bar{\mathcal I}^{i}(\mathcal{D}_{io}^{\mathrm n})$ further indicates the degradation of internal prediction invariance.

\begin{figure}[!htpb]
    \centering
    \includegraphics[width=0.95\linewidth]{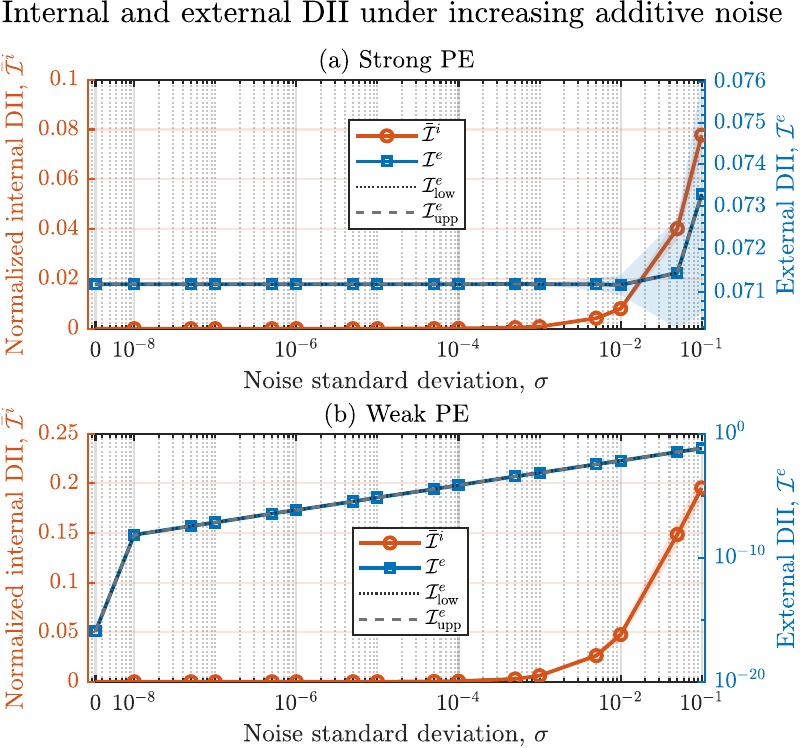}
    \caption{Internal and external DII under increasing additive noise.} 
    \label{fig:internal_external_dii_noise}
\end{figure}
For Dataset B, $\mathcal I^e(\mathcal{D}_{io}^{\mathrm n})$ is close to zero in the low-level noise, consistent with insufficient excitation. As noise increases, however, $\mathcal I^e(\mathcal{D}_{io}^{\mathrm n})$ may rise spuriously due to noise-induced singular values. Hence, in the moderate-level noise, the external DII alone may not reliably determine whether a noisy dataset is weakly or strongly exciting due to the wide range of threshold in Remark \ref{rem:DII_thresholds}. Nevertheless, the internal DII can provide a complementary diagnostic under large-level noise due to the significantly increased $\bar{\mathcal I}^{i}(\mathcal{D}_{io}^{\mathrm n})$. Therefore, the example indicates that internal and external DIIs should be interpreted jointly under noisy conditions.
\end{example}

\section{Conclusion}\label{Conclusion}

Motivated by direct data-driven predictive control, this paper studied how to quantify the capability of a finite input-output dataset to characterize the dynamics of an unknown LTI system within a behavioral framework. Rather than assessing data quality through system-dependent priors or prescribed excitation conditions, the proposed framework evaluates this characterization capability directly in the data-induced trajectory space. The central idea is to decompose behavioral data informativity into two complementary components: internal informativity, which concerns response uniqueness under admissible prescribed trajectory conditions, and external informativity, which concerns the coverage and robustness of the relevant behavioral subspace.

For internal informativity, we established a nullspace-inclusion characterization of prediction invariance and developed a normalized internal DII for noisy data. The index is entirely data-dependent and is supported by a perturbation bound that relates informativity degradation to the noise level and relevant spectral gaps. For external informativity, we proposed a restricted singular-value-ratio index that quantifies behavioral coverage and conditioning beyond binary rank or persistent-excitation tests. When the system order is unknown, the internal DII also provides a practical approach of identifying a plausible system lag and bracketing the target dimension required by the external DII. Together, the two indices yield a computable and quantitative criterion for assessing the inherent system-characterization capability of finite trajectory data. Numerical examples demonstrated their complementary roles: a dataset may preserve internal response uniqueness while providing insufficient external coverage, whereas severe noise may artificially improve apparent external completeness while degrading internal uniqueness.

For direct data-driven predictive control, the proposed criterion can provide a data-side assessment before the collected trajectories are used for prediction and control, thereby supporting dataset evaluation, comparison, and selection. The same perspective may also be useful in related data-driven modeling and predictive-control frameworks, including system identification followed by MPC and subspace predictive control. Although the present work does not establish a direct quantitative link between the proposed DIIs and closed-loop control performance, the indices may serve as informative indicators of prediction reliability and data adequacy. Establishing such links and incorporating the proposed criterion into online data selection and controller design constitute meaningful directions for future work.

\ifCLASSOPTIONcaptionsoff
  \newpage
\fi

\bibliographystyle{IEEEtran}
\bibliography{refs}
\end{document}